\documentclass[sigconf]{acmart}

\usepackage{acmart-taps}
\usepackage{framed}
\usepackage{acronym}
\usepackage{tabularx}

\acrodef{CSCL}{Computer-Supported Collaborative Learning}
\acrodef{ITS}{Intelligent Tutoring Systems}
\acrodef{LA}{Learning Analytics}
\acrodef{LLMs}{Large Language Models}
\acrodef{LLM}{Large Language Model}
\acrodef{GenAI}{Generative AI}
\acrodef{HCAI}{Human-Centered AI}

\definecolor{framecolor}{rgb}{0.8,0.2,0.2} 
\renewenvironment{framed}{%
  \setlength{\FrameSep}{8pt}%
  \MakeFramed{\advance\hsize-\width \FrameRestore}}%
 {\endMakeFramed}

\AtBeginDocument{%
  }

\copyrightyear{2027}
\acmYear{2027}
\setcopyright{cc}
\setcctype{by}
\acmConference[IUI '27]{32nd International Conference on Intelligent User Interfaces}{February 08--11, 2027}{Helsinki, Finland}
\acmBooktitle{32nd International Conference on Intelligent User Interfaces (IUI '27), February 08--11, 2027, Helsinki, Finland}
\acmDOI{10.1145/3817122.3872896}
\acmISBN{979-8-4007-2765-8/2027/02}
\makeatletter
\@ifundefined{KV@Gin@artifact}{\define@key{Gin}{artifact}[true]{}}{}
\makeatother

\begin{document}

\title[Designing Interfaces for GenAI in Education]{Designing Interfaces for GenAI in Education: A Systematic Survey of Interactive Systems in HCI and AIED Research}
\author{Sizhe Cheng}
\affiliation{%
  \department{College of Computing and Data Science}
  \institution{Nanyang Technological University}
  \city{Singapore}
  \country{Singapore}
}
\email{sizhe003@e.ntu.edu.sg}

\author{Black Sun}
\affiliation{%
  \department{Department of Computer Science}
  \institution{Aarhus University}
  \city{Aarhus}
  \country{Denmark}
}
\email{black.sun.hci@gmail.com}

\author{Fengyan Lin}
\affiliation{%
  \department{Department of Computer Science and Engineering}
  \institution{Hong Kong University of Science and Technology}
  \city{Hong Kong}
  \state{Hong Kong}
  \country{China}
}
\email{fengyan.lin@connect.ust.hk}

\author{Zhilan Zhou}
\affiliation{%
  \department{National Institute of Education}
  \institution{Nanyang Technological University}
  \city{Singapore}
  \country{Singapore}
}
\email{zhilan.zhou@nie.edu.sg}

\author{Yong Wang}
\authornote{Corresponding author.}
\affiliation{%
  \department{College of Computing and Data Science}
  \institution{Nanyang Technological University}
  \city{Singapore}
  \country{Singapore}
}
\email{yong-wang@ntu.edu.sg}

\renewcommand{\shortauthors}{Cheng et al.}

\newcommand{\fengyan}[1]{#1}

\begin{abstract}

Generative AI (GenAI) is reshaping the educational landscape, marking a shift from the scripted, retrieval-based interactions of traditional educational systems to dynamic, generation-based partnerships. However, general-purpose chat interfaces often default to an oracle paradigm, providing immediate outputs that bypass the productive struggle essential for learners and the professional agency required for educators. To move beyond one-shot chat, HCI and AIED researchers have developed purpose-built interactive systems that use custom controls, visual representations, and staged workflows to shape how learners and educators work with AI, yet these designs remain fragmented across isolated scenarios. To consolidate this work, we systematically review 111 papers on evaluated interactive systems across ten HCI and learning-technology venues. Grounded in established theories of engagement and self-regulated learning, our analysis structures the domain of GenAI-based education, identifying how shared interaction needs are addressed through specific interaction mechanisms across both learner-facing and educator-facing tools. This survey contributes (1) a Needs-to-Mechanism design space that systematically links stakeholders and interaction needs to concrete interaction mechanisms; and (2) a critical analysis of gaps in current interaction design that yields a research agenda for future human-AI educational systems.

\end{abstract}


\begin{teaserfigure}
    \centering
    \includegraphics[width=\textwidth]{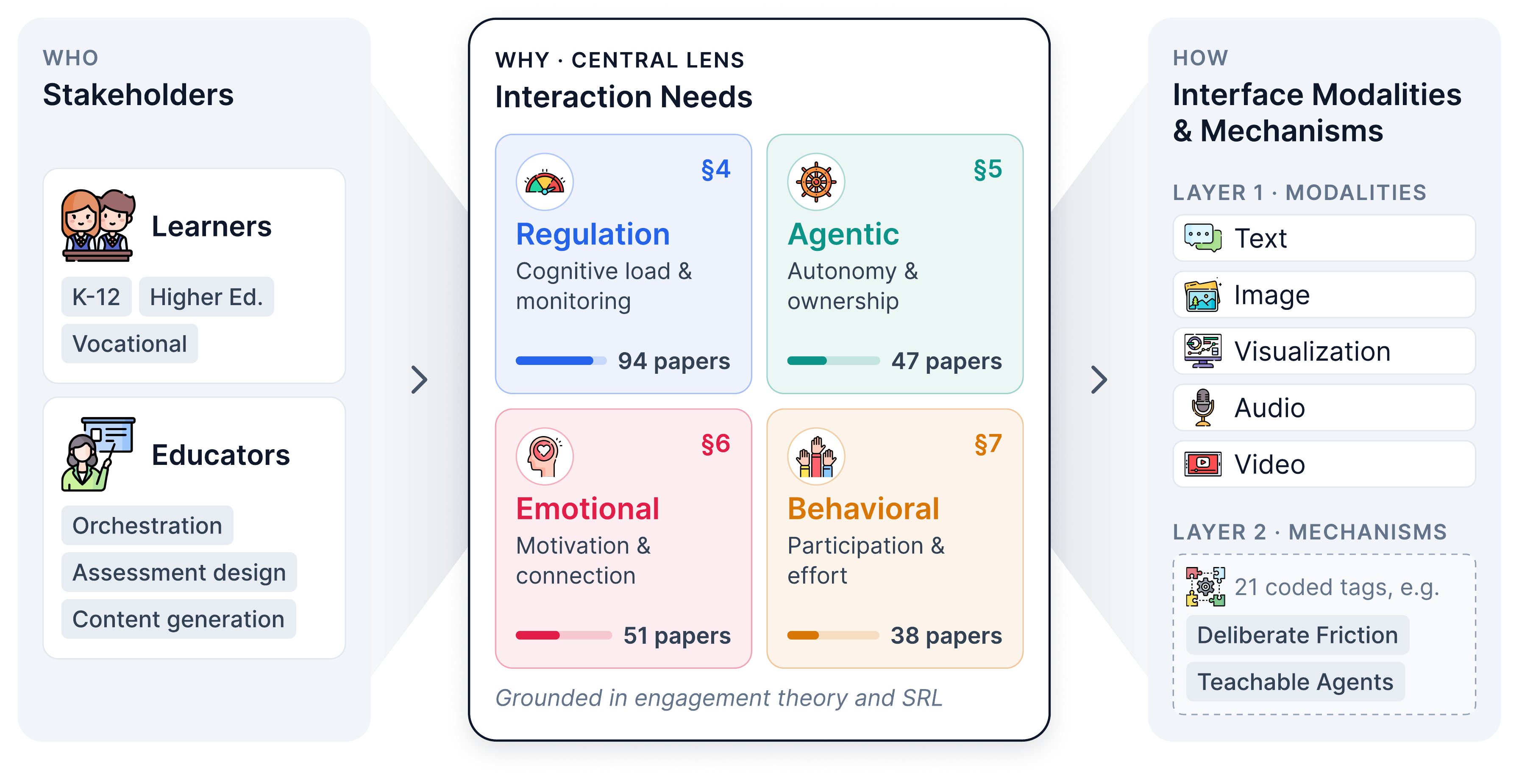}
    \caption{The Who-How-Why coding scheme. We map the literature through three dimensions: Stakeholders (Who), Interface Modalities and Mechanisms (How), and Interaction Needs (Why). Stakeholders and the two How layers provide the descriptive variables of the design space, while Interaction Needs serve as the central lens through which we organize our analysis of pedagogical strategies.}
    \Description{Three panels show the framework. The left panel (Who) lists stakeholders: learners (K-12, higher education, vocational) and educators (orchestration, assessment design, content generation). The highlighted central panel (Why) shows the four interaction needs that organize Sections 4 to 7, with paper counts out of 111: Regulation (94), Agentic (47), Emotional (51), and Behavioral (38). The right panel (How) lists interface modalities (text, image, visualization, audio, video) and 21 coded interaction mechanisms, for example deliberate friction and teachable agents. Arrows run from Who through Why to How.}
    \label{fig:interface_example}
\end{teaserfigure}

\maketitle

\section{INTRODUCTION}

The field of educational technology is undergoing a rapid paradigm shift, transitioning from static, pre-defined scripts to dynamic, generative capabilities. For decades, traditional tools such as \ac{CSCL} and \ac{ITS} operated under fixed rules. These systems relied on pre-defined scripts, meaning they could only respond to scenarios anticipated by their developers~\cite{Chan2024CSCL, Ferguson2012LearningAnalytics}. While structured, they lacked the flexibility to handle the unpredictable nature of real learning. The arrival of \ac{GenAI} expands the space of possible responses beyond these constraints. Unlike their predecessors, GenAI synthesizes information in real time, capable of co-constructing knowledge and interpreting complex intent with high versatility~\cite{wang2024large, Yan2024Promises}.
However, this capability creates a paradox when accessed through standard chat interfaces. Driven by efficiency-oriented designs, they often default to an oracle paradigm—an interaction model characterized by immediate exchanges that directly provide complete and polished answers to user queries~\cite{Amoozadeh2024Student-AI, PromptHelgertWS25}. This mode can undermine educational effectiveness: for learners, it removes the productive struggle necessary for understanding; for educators, it erodes professional agency, turning them into passive consumers rather than active designers~\cite{ScaffoldCrutchWang25, UnderstandingLiuHSKW25,TutorCraftEaseKangZPZLWHTD25}. Crucially, while their objectives differ, the underlying failure is identical: the ``oracle'' interaction model bypasses the cognitive engagement required for both deep learning and effective teaching~\cite{Zulu2017The, educsci15101304}.

Countering these risks requires more than stronger models or better prompts: as long as interaction remains confined to a one-shot chat box, the interface itself pushes users toward passive consumption. HCI and AIED researchers have therefore developed purpose-built \textit{interactive systems} that reshape how learners and educators act on AI output—for example, gating hints behind planning steps~\cite{PlanPhungCWSB25}, decomposing complex logic into editable visual trees~\cite{DBoxMaWZMW25}, constraining generation with structured widgets~\cite{LessonPlannerFanCWP24}, or visualizing learner--AI chat logs for educators~\cite{StuGPTVizChenWXSLZQ25}. Through such observable interface mechanisms, interactive systems determine when AI intervenes, what remains inspectable, and who retains control.

However, these systems remain highly fragmented. Solutions are often siloed by specific educational scenarios; innovations in coding assistants, writing aides, and family support tools evolve in isolation, even though they address similar interaction challenges. Moreover, there is a critical lack of consensus on how to match specific educational contexts to these interaction choices. For instance, the design requirements for sustaining attention in a high-pressure lecture are different from those for fostering emotional bonding in a family setting. This fragmentation creates a gap for researchers and system designers: they lack a clear roadmap for matching identified problems with referenceable interaction strategies. While recent surveys have begun to catalog the specific needs, they fail to construct a coherent framework to systematically align interaction strategies with the nuanced requirements of diverse learning scenarios~\cite{bdcc9090237}.

To bridge this divide, this paper synthesizes a unified framework grounded in established theories of student engagement and Self-Regulated Learning (SRL), complemented by Self-Determination Theory (SDT)~\cite{fredricks2004school, zimmerman2002becoming, ryan2000selfdetermination, reeve2011agency}. We conducted a systematic review of 111 papers from premier Human-Computer Interaction (HCI) and learning-technology venues using a \textbf{``Who-How-Why'' coding scheme} (Figure~\ref{fig:interface_example}): coding \textit{Who} uses the system, \textit{How} the interface works (modalities and UI mechanisms), and \textit{Why}—which educational need it targets. We \textbf{organize this survey by interaction needs} (the ``Why''), grouping studies across domains around shared goals such as scaffolding complex logic and sustaining motivation. This organization helps designers identify which interaction strategies (the ``How'') address a given educational need and for whom (the ``Who'').

Our unit of analysis is the evaluated interactive GenAI artifact and its observable interface mechanisms, coded at the paper level across 111 studies identified from ten premier HCI and learning-technology proceedings (detailed in Section~\ref{sec:methodology}). We intentionally focus on these venues rather than broader education journals (e.g., \textit{Computers \& Education}, \textit{IJAIED}, \textit{BJET}), which predominantly report adoption, perceptions, or learning outcomes instead of user interfaces. This learning-sciences literature grounds our theory-derived \textit{Why} dimensions~\cite{fredricks2004school, reeve2011agency, zimmerman2002becoming, ryan2000selfdetermination}. Accordingly, our goal is to characterize the interaction design space of the systems evaluated, rather than to generalize about adoption across the field.

In summary, this paper makes the following contributions:
\begin{itemize}
\item \textbf{A Needs-to-Mechanism design space for educational GenAI interfaces.} We map four theory-derived interaction needs (\textit{Regulation}, \textit{Agentic}, \textit{Emotional}, and \textit{Behavioral}) onto 21 reliability-coded, observable UI mechanisms ($\kappa = 0.88$; Table~\ref{tab:why_mechanism_matrix} and Appendix Table~\ref{tab:layer2_codebook}), synthesizing how interfaces designed for learners and educators can go beyond the generic chat paradigm.
\item \textbf{A critical analysis of gaps and a research agenda.} We report descriptive patterns in the reviewed papers. For example, 82 of 111 include no long-term evaluation component, and 104 of 111 rely on proprietary model APIs. We then turn them into guidelines for future design and evaluation. These counts describe the reviewed papers and are not intended as estimates of the prevalence of GenAI systems in education as a whole.
\end{itemize}

The remainder of this paper reviews related surveys (Section~\ref{sec:related}), details our review methodology (Section~\ref{sec:methodology}), analyzes the dimensions of needs with their corresponding design strategies (Sections~\ref{sec:regulation}--\ref{sec:behavioral}), and discusses implications for future learner--AI and educator--AI interaction (Section~\ref{sec:discussion}).

\section{Related Reviews and Positioning}\label{sec:related}

The growing presence of \ac{GenAI} in education has led to a rapidly expanding body of survey literature~\cite{bdcc9090237}. However, existing reviews predominantly structure the field through technological, general pedagogical, or theoretical lenses, often overlooking the crucial role of interaction design in mediating learner experiences.
In this section, we synthesize prior work into two categories: surveys focused on technological landscapes and those focused on human implications. We then show how prior reviews leave out concrete interface design and explain how our survey fills that gap.

\subsection{The Landscape of GenAI in Education: Capabilities and Adoption}

A significant portion of the literature focuses on mapping the technological capabilities and deployment patterns of \ac{GenAI} in education. These reviews answer the questions of \textit{what} the technology can do and \textit{where} it is being applied.

\textbf{Technological Capability Surveys.}
Surveys in this category primarily categorize underlying models and their functional roles.
Works such as~\cite{garcia2025review} trace the evolution from Transformer architectures to contemporary \ac{LLMs}, examining their transformative impact on educational methods.
Others specifically analyze the modalities of GenAI tools; for instance, \citeauthor{heilala2025beyond} noted the predominance of text-based tools and the relative scarcity of voice and image modalities in current educational applications~\cite{heilala2025beyond}.
From a functional perspective, researchers have systematically categorized GenAI tools into pedagogical tasks such as content generation, automated assessment, and feedback provision~\cite{yan2024practical, Lee2024HarnessingGAA, Chu2025LLMAFA, ogunleye2024systematic}, effectively establishing the technical feasibility of these systems.

\textbf{Application Trends.}
Complementing the technical focus, broader surveys map the extent of \ac{GenAI} adoption across disciplines and educational stages. These works identify application trends, such as the concentration of research in higher education versus K-12, and aggregate general outcomes regarding academic integrity and efficiency~\cite{bdcc9090237}. For example, \citeauthor{pelaez2024impact} conducted a systematic literature review analyzing LLM integration in higher education through the lens of Education 4.0~\cite{pelaez2024impact}. Similarly, \citeauthor{dong2024large} mapped the field's trajectory by analyzing publication trends and keyword co-occurrences, identifying key application clusters ranging from medical education to language learning~\cite{dong2024large}, while \citeauthor{yan2024practical} categorized the applications of large language models in this field into nine main categories~\cite{yan2024practical}. More recently, \citeauthor{GenerativeOrdoumpozanisKZC25} reviewed 95 case studies across education, arts, and heritage to distill generic interface and interaction patterns~\cite{GenerativeOrdoumpozanisKZC25}, yet did not link these patterns to the specific interaction needs that our Needs-to-Mechanism design space targets.

\subsection{Human Implications: Risks, Ethics, and Theoretical Frameworks}
\label{sec:rel_human}

Parallel to the technological discourse, a growing body of literature examines the \textit{human implications} of GenAI, focusing on the risks of automation and the theoretical principles required to safeguard human agency.

A substantial body of literature critically examines the multifaceted risks of integrating generative AI into educational contexts.
\fengyan{These concerns broadly encompass four interrelated dimensions: }
(1) cognitive risks, including cognitive outsourcing and the erosion of learners' cognitive autonomy;
(2) reliability risks, particularly the phenomenon of AI hallucination, where models generate plausible but factually incorrect information that may mislead students;
(3) equity and integrity risks, spanning threats to academic integrity and algorithmic bias that may perpetuate or amplify existing educational inequalities;
and (4) privacy risks, including exposure or misuse of student and teacher data~\cite{nzenwata2024systematic, kasneci2023chatgpt, bernstein2025beyond}.

\subsection{Positioning: The Missing Interaction Layer}

\begin{table*}[t]
\caption{Prior reviews of GenAI in education compared with this survey. Only \citeauthor{GenerativeOrdoumpozanisKZC25} and this survey code interface-level interaction mechanisms, and only this survey links them to educational needs.}
\label{tab:prior_surveys}
\Description{A three-column table comparing eleven prior reviews of GenAI in education with this survey by corpus and organizing lens. Prior reviews are grouped by task, role, or application domain, by model or modality, and by interface. Their corpora range from perspectives with no fixed corpus to 4,175 papers. Only Ordoumpozanis et al. organize the field around interface archetypes, without linking them to educational needs; this survey links 21 coded interface mechanisms to four theory-derived needs across 111 evaluated HCI and AIED systems.}

\centering
\small
\setlength{\tabcolsep}{5pt}
\renewcommand{\arraystretch}{1.12}

\begin{tabularx}{\textwidth}{@{}
  >{\hsize=.80\hsize\linewidth=\hsize\raggedright\arraybackslash}X
  >{\hsize=.85\hsize\linewidth=\hsize\raggedright\arraybackslash}X
  >{\hsize=1.35\hsize\linewidth=\hsize\raggedright\arraybackslash}X@{}}
\toprule
\textbf{Review} &
\textbf{Corpus} &
\textbf{Organizing lens} \\
\midrule

\multicolumn{3}{@{}l}{\textit{By task, role, or application domain}} \\
Yan et al.~\cite{yan2024practical}
    & 118 LLM-in-education papers
    & Educational tasks; practical and ethical challenges \\
Yan et al.~\cite{Yan2024Promises}
    & No fixed corpus (perspective)
    & Promises and challenges for human learning \\
Chu et al.~\cite{Chu2025LLMAFA}
    & No fixed corpus (technical survey)
    & Task-centric taxonomy of LLM agents \\
Lee \& Moore~\cite{Lee2024HarnessingGAA}
    & 10 GenAI-feedback papers
    & Feedback contexts, purposes, and system traits \\
Dong et al.~\cite{dong2024large}
    & 94 LLM-in-education papers
    & Application domains; keyword clusters \\
Ogunleye et al.~\cite{ogunleye2024systematic}
    & 355 GenAI teaching-and-learning papers
    & Bibliometric trends; LDA topics \\
Pel\'aez-S\'anchez et al.~\cite{pelaez2024impact}
    & 83 higher-education LLM papers
    & Education 4.0 pedagogies in higher education \\
Bouguettaya et al.~\cite{bdcc9090237}
    & 40 GenAI-in-education surveys
    & Definitions, frameworks, levels, challenges \\
\addlinespace[3pt]
\multicolumn{3}{@{}l}{\textit{By model or modality}} \\
Garc\'ia-M\'endez et al.~\cite{garcia2025review}
    & 29 LLM-tutor papers
    & Tasks and models of LLM-based tutors \\
Heilala et al.~\cite{heilala2025beyond}
    & 4,175 GenAI-in-education papers
    & Topic-modeled generative modalities (text-to-text vs.\ multimodal) \\
\addlinespace[3pt]
\multicolumn{3}{@{}l}{\textit{By interface}} \\
Ordoumpozanis et al.~\cite{GenerativeOrdoumpozanisKZC25}
    & 95 GenAI interface case studies
    & Generic interface archetypes and interaction patterns across education, arts, and heritage; not linked to educational needs \\
\midrule

\textbf{This survey}
    & 111 evaluated HCI and AIED systems
    & 21 coded interface mechanisms linked to 4 theory-derived educational needs ($\kappa=0.88$) \\
\bottomrule
\end{tabularx}%

\end{table*}

Previous surveys have generally organized the field by task, role, application domain, model, or modality. \citeauthor{GenerativeOrdoumpozanisKZC25}~\cite{GenerativeOrdoumpozanisKZC25} code interface patterns but do not link them to educational needs. Table~\ref{tab:prior_surveys} summarizes this positioning.

Taken together, prior system-centric and human-centered reviews offer a comprehensive understanding of \textit{what} generative AI can do in education and \textit{why} issues of risk, agency, and ethics matter.
However, a critical gap remains at the intersection of these two perspectives: the lack of intermediate-level knowledge that translates capabilities and values into concrete \textit{interaction design}.

On one hand, technological surveys treat the interface as a passive channel for model outputs, ignoring how UI design shapes learner engagement.
On the other hand, \ac{HCAI} frameworks set high-level goals such as learner agency~\cite{hughes2025design}, but rarely specify which UI controls or interaction workflows achieve them.
Consequently, key design questions remain underexplored: How should control be distributed dynamically between learners and generative systems? What forms of feedback effectively mitigate cognitive risks without inducing over-reliance?

To bridge this gap, we present a systematic review and a Needs-to-Mechanism design space that focuses specifically on the \textit{how} of learner--AI interaction.
Unlike prior works that map adoption trends or catalog risks, we deconstruct the interaction process into core dimensions, providing actionable design strategies to align system capabilities with educational values.

\section{Methodology}
\label{sec:methodology}

To systematically map the design space of GenAI interfaces in education, we conducted a systematic literature review following the \textbf{PRISMA} guidelines~\cite{moher2010preferred}. Our review focuses on the intersection of HCI and Learning Sciences, targeting premier venues bridging technical innovation with pedagogical evaluation.

\subsection{Search Strategy and Eligibility Criteria}

We focused our search on top-tier HCI and learning-technology proceedings published between 2022 and 2025, aligning with the emergence of high-fidelity generative models. Specifically, we searched ACM CHI, UIST, CSCW, IUI, DIS, UbiComp, IEEE VIS (papers published in IEEE TVCG), ACM L@S, LAK, and AIED. Initial screening was completed in December 2025, with ACM L@S and LAK yielding no eligible systems.
IUI was added to the venue set after this initial screening and processed with the same query and eligibility criteria. We centered the corpus on interaction- and systems-oriented venues rather than education journals (e.g., \textit{Computers \& Education}, \textit{IJAIED}, \textit{BJET}), as our focus is concrete interface artifacts rather than pedagogical efficacy.

We queried the DBLP Computer Science Bibliography using a comprehensive Boolean keyword string spanning three dimensions:
\begin{itemize}
    \item \textit{Generative Technologies \& AI}: ``agentic'', ``RAG'', ``NLP'', ``GPT'', ``artificial intelligence'', ``language model'', ``LLM'', ``VLM'', ``multi-agent'', ``prompt'', ``AI-mediated'', ``AI-guidance'', ``AI-assistance'', ``AI-enhanced'', ``machine learning'', ``deepfake'', and ``deep learning''.
    \item \textit{Educational Context}: ``child*'', ``grade'', ``lecture'', ``elementary'', ``awareness'', ``instructional'', as well as specific subject domains (e.g., ``reading'', ``writing'', ``mathematic'', ``language'', ``communication'').
    \item \textit{Interaction \& Application Modalities}: ``interface*'', ``game'', ``robot'', ``peer'', ``project'', ``conversation'', ``creative'', and ``application''.
\end{itemize}

We omitted standalone ``learning'' because an ablation showed it introduced substantial noise from technical compounds like ``deep learning'', whereas excluding those compounds with NOT would have wrongly dropped relevant studies.

To ensure selected papers contributed actionable design knowledge rather than mere technical benchmarks or adoption surveys, we applied strict eligibility criteria. Papers were \textbf{included} if they:
\begin{itemize}
    \item \textbf{Utilized GenAI} capable of generating novel content (text, code, image, audio).
    \item \textbf{Targeted explicit educational goals}, including cognitive acquisition, practical skills, metacognitive regulation, or socio-emotional development.
    \item \textbf{Presented a custom interface or structured interaction artifact} (e.g., a purpose-built system, novel plugin, or specific workflow adaptation), rather than relying exclusively on general-purpose commercial interfaces (e.g., the default ChatGPT web client).
    \item \textbf{Conducted empirical system evaluation} involving human users, excluding purely theoretical inquiries, broad attitude surveys, or optimization benchmarks.
\end{itemize}

\begin{figure}[htbp]
    \centering
    \includegraphics[width=\columnwidth]{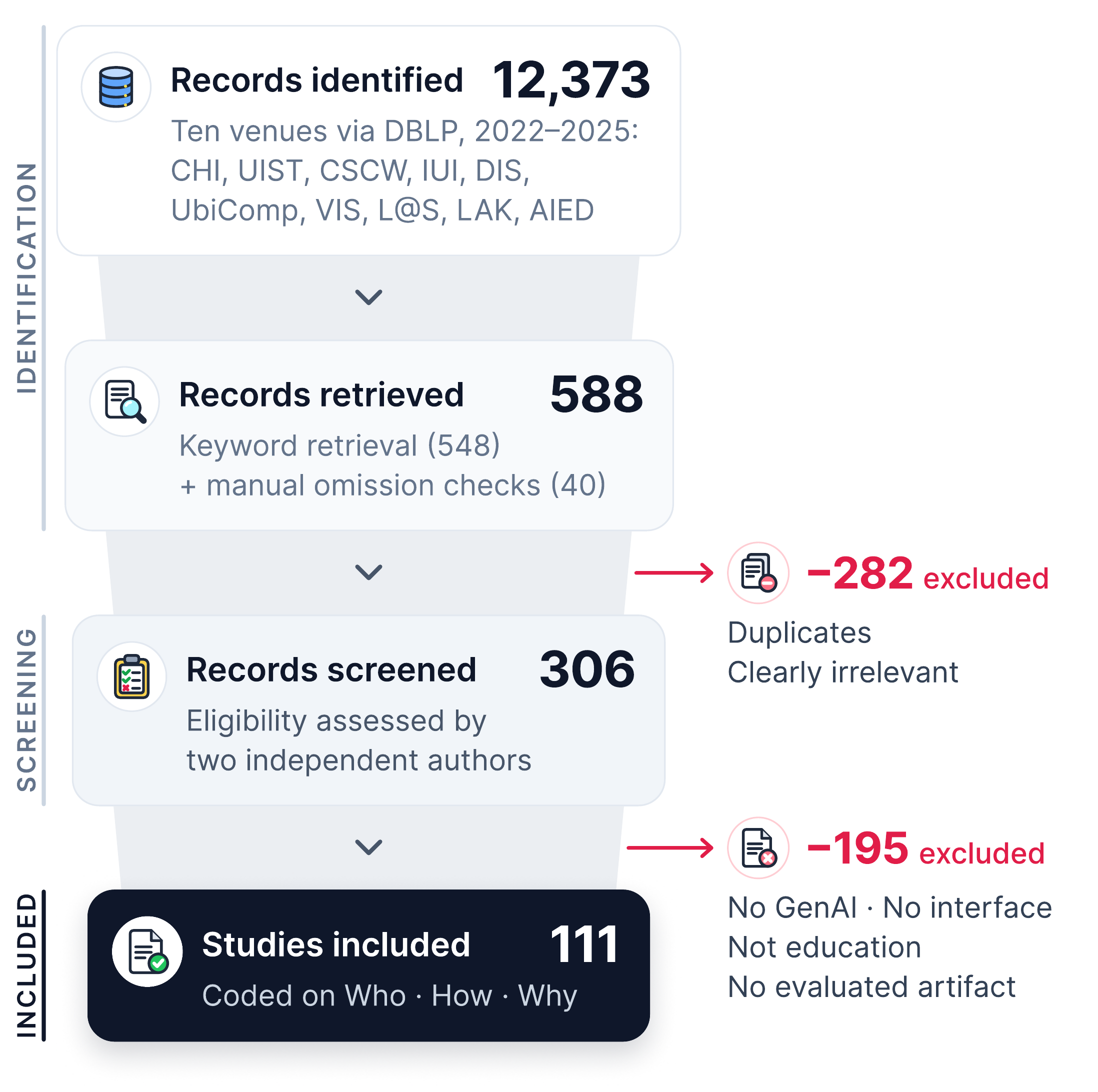}
    \caption{\textbf{PRISMA Flow Diagram.} The selection process combined Boolean keyword retrieval with manual omission checks across ten venues, resulting in a final corpus of 111 papers.}
    \Description{Flowchart begins with 12,373 search records across ten HCI and learning-technology venues. The 588 candidates include 548 from keyword search and 40 from manual checks. Removing 282 duplicates or clearly irrelevant records leaves 306 for screening. Screening excludes 195, leaving 111 studies.}
    \label{fig:prisma}
\end{figure}

We \textbf{excluded} papers if they functioned purely as automated content generation pipelines without interactive authoring interfaces, or if they evaluated general-purpose tools without specific pedagogical adaptations. Figure~\ref{fig:prisma} presents our PRISMA flow diagram and exclusion criteria (No GenAI, No Interface, Not Education, No Evaluated Artifact).

\subsection{Study Selection}

Across the ten venue proceedings, 12,373 records were considered; Boolean keyword retrieval yielded 548 records and manual omission checks added 40, producing 588 candidate records. The 40 papers were obtained using the same criteria by collecting educational/learning activities from these venues (32) and backward/forward snowballing restricted to the same venues (8). We removed 282 duplicate and clearly irrelevant records. Two authors independently assessed the remaining 306 candidates against the eligibility criteria above, resolving disagreements through discussion and retaining 111 papers, listed in Tables~\ref{tab:paper_analysis_appendix}--\ref{tab:paper_analysis_appendix_end} in the Appendix. Figure~\ref{fig:venue-chart} shows their distribution by year and venue. We release the screening log in the supplementary material.

\begin{figure*}[t]
    \centering
    \includegraphics[width=\textwidth]{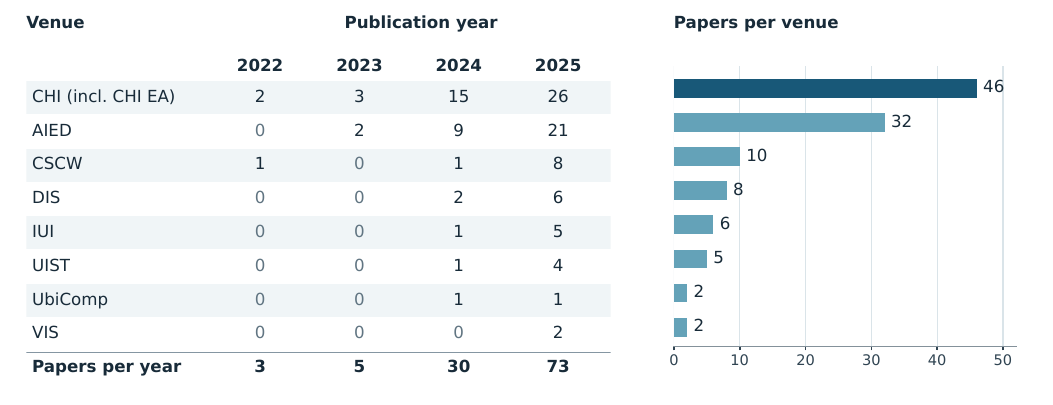}
    \caption{Distribution of the 111 reviewed papers by year and venue. The left table gives each venue's per-year counts, and bars show each venue's total across 2022–2025. CHI contributes the largest share (46), followed by AIED (32), CSCW (10), DIS (8), and IUI (6).}
    \Description{A table on the left lists paper counts by venue and publication year, with yearly totals of 3 papers in 2022, 5 in 2023, 30 in 2024, and 73 in 2025. Horizontal bars on the right show each venue's total: CHI including CHI Extended Abstracts (46), AIED (32), CSCW (10), DIS (8), IUI (6), UIST (5), UbiComp (2), and VIS (2).}
    \label{fig:venue-chart}
\end{figure*}

We then coded each paper along the three axes of our Who-How-Why coding scheme---\textit{Stakeholders} (Who), \textit{Interface Modalities \& Mechanisms} (How), and \textit{Interaction Needs} (Why)---detailed in the following subsections.

\subsection{The Who-How-Why Coding Scheme}

To navigate the rapidly expanding interfaces for GenAI in education, we constructed the Who-How-Why coding scheme; applying it to all 111 papers yields the Needs-to-Mechanism design space (Table~\ref{tab:why_mechanism_matrix}).

\textbf{Deriving the Core Dimensions.} We synthesized a bottom-up thematic analysis of the surveyed educational tools with top-down theoretical foundations from the learning sciences.

We ground our analytical framework in the established Multidimensional Structure of Student Engagement~\cite{fredricks2004school}. This theory posits that effective learning requires alignment across three distinct dimensions: Behavioral (what learners do), Emotional (how learners feel), and Cognitive (what learners think). These three dimensions have traditionally captured the majority of learner experience, summarizing their actions, affective reactions, and mental strategies.

However, traditional frameworks often overlook that students actively shape their learning. Addressing this limitation, Reeve et al. expanded the framework by arguing for a fourth dimension: Agentic Engagement~\cite{reeve2011agency}. Drawing on Bandura's view of agency as intentional action, they argued that students actively shape instruction by expressing preferences and offering suggestions~\cite{bandura2006toward}.

Building on the Behavioral, Emotional, and Cognitive dimensions discussed above, this fourth dimension maps onto a central tension introduced by GenAI in learning, i.e., the tension between algorithmic automation and learner autonomy. While the AI can now generate content and reduce behavioral effort, it risks eroding the learner's role as the primary agent of knowledge construction and undermining educators' professional agency in instructional design~\cite{Zulu2017The,educsci15101304}. Consequently, drawing on engagement theory and SRL, we retain Behavioral, Emotional, and Agentic engagement as three need families. We then derived regulation as a fourth need family specific to generative AI, encompassing cognitive and metacognitive regulation.

Accordingly, we code each paper along three axes: (1) \textbf{Who} uses the system, (2) \textbf{How} the interface presents information and structures interaction, and (3) \textbf{Why}—which learning need those choices address.
Each element is necessary: an interaction without a user, an interface, or a pedagogical goal cannot be fully specified.

The following three subsections unpack the three facets of the coding scheme in Figure~\ref{fig:interface_example}: Who, How, and Why, in turn.

\subsection{Stakeholders (``Who'')}
The first facet identifies the active users: \textit{Learners} (spanning K-12, higher education, and vocational stages) and \textit{Educators} (focused on orchestration, assessment design, and content generation). Because a system can serve either group or both, we code each paper as learner-only, educator-only, or both.

\begin{figure}[htbp]
    \centering
    \includegraphics[width=\columnwidth]{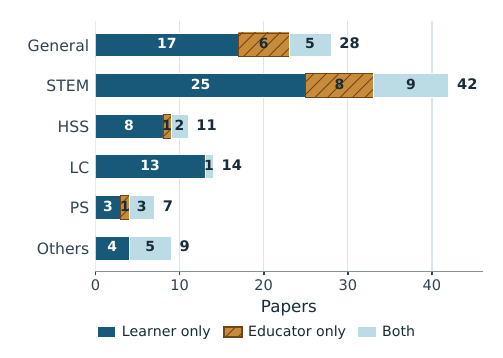}
    \caption{Distribution of reviewed papers by target user and disciplinary domain. Each horizontal bar stacks papers on learner-only tools (dark blue), educator-only tools (hatched brown), and tools serving both (light blue); the number at the end of each bar is the domain total. Rows list disciplinary domains: General, STEM, HSS (Humanities and Social Sciences), LC (Language and Communication), PS (Practical Skills), and Others.}
    \Description{Horizontal stacked bars, one per domain, split papers into learner-only, educator-only, and both. Learner-only tools lead in General (17 of 28), STEM (25 of 42), humanities and social sciences (8 of 11), and language and communication (13 of 14), tie with tools for both audiences in practical skills (3 each, 7 total), and trail tools for both audiences in other domains (4 versus 5, 9 total). Educator-only counts range from zero to eight.}
    \label{fig:user-data}
\end{figure}

Figure~\ref{fig:user-data} presents the breakdown of the reviewed papers across stakeholder types and disciplinary domains. STEM accounts for the highest number of papers (42 total), followed by General (28) and LC (14). Across most domains, papers on learner-only tools constitute the majority, including 25 papers in STEM and 17 in General. This concentration shows that current design research skews toward STEM and learner-only tools.

\subsection{Interface Modalities and Mechanisms (``How'')}
This dimension defines the specific mechanisms and sensory channels through which the interaction takes place. While the literature presents a variety of tools, we observe that ``how'' a system supports learning is not defined solely by its interface modality (e.g., text vs. video), but by how these modalities are orchestrated to support learning.

We classify the interface paradigms into two layers. The first is the modality layer. It describes the primary sensory channels used for user input and output.
\begin{itemize}
    \item \textbf{Text-based Interfaces:} Modalities that process textual data, functioning as input channels for prompts and code, or as output channels for linear, turn-based natural language.
    \item \textbf{Image-based Interfaces:} Modalities that handle static visual information, distinguishing between user-provided captures (e.g., screenshots) as inputs and system-retrieved (e.g., web images) or AI-generated content as outputs.
    \item \textbf{Visualization Dashboards:} Output-oriented modalities that distill complex data into structured visual representations, such as node-based or canvas-based layouts.
    \item \textbf{Audio-based Interfaces:} Modalities that capture inputs via voice commands or ambient sound, and deliver outputs through speech synthesis and auditory feedback.
    \item \textbf{Video-based Interfaces:} Modalities that process dynamic visual streams, differentiating between environmental inputs (e.g., live camera feeds, Zoom recordings) and pedagogical outputs (e.g., retrieved educational clips, AI avatars).
\end{itemize}

\begin{figure}[htbp]
    \centering
    \includegraphics[width=\columnwidth]{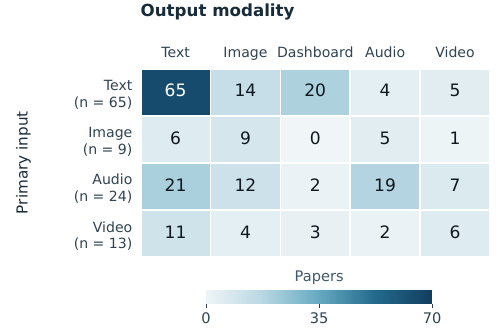}
    \caption{Output modalities by primary input modality (n = 111). Each row is a mutually exclusive primary-input
group. Cells show how many papers in that group report the corresponding output modality. Multiple output
modalities can be coded for a paper. Dashboard denotes
a visualization dashboard.}
    \Description{A heatmap with four rows for primary input modality (text, 65 papers; image, 9; audio, 24; video, 13) and five columns for output modality (text, image, dashboard, audio, video); darker cells indicate more papers. Text input pairs with text output 65 times. Audio input pairs almost as often with audio output as with text output, 19 versus 21. Image input pairs most often with image output, at nine.}
    \label{fig:input-output}
\end{figure}

Figure~\ref{fig:input-output} illustrates the relationship between input and output modalities reported in the reviewed papers. Text remains the dominant input modality and is most frequently paired with text output. Non-text primary inputs also appear (46/111 papers: audio 24, video 13, image 9). Audio and video inputs are most often paired with text output (21 and 11), and audio input almost as often with audio output (19), whereas image inputs are most often paired with image output (9).

The second is the mechanism layer, which contains the recurring interaction patterns that turn a raw modality into a pedagogical scaffold. Each modality supports specific interaction mechanisms. For example, a Visualization Dashboard can be deployed to facilitate Learner--LLM Co-Decomposition, whereas a Text Interface might be deployed to implement a Planning-First Workflow. We summarize the typical interaction mechanisms in the subsequent sections. The complete codebook of the 21 mechanism tags, with definitions, decision rules, and anchor examples, is given in Table~\ref{tab:layer2_codebook} in the Appendix.

\subsection{Interaction Needs (``Why'')}
Drawing from established frameworks of engagement and self-regulated learning~\cite{fredricks2004school, reeve2011agency, bandura2006toward, zimmerman2002becoming}, complemented by SDT~\cite{ryan2000selfdetermination}, we synthesize these into four theory-derived dimensions of needs that GenAI interfaces in education must address:

\begin{itemize}
    \item \textbf{Regulation:} Needs related to managing cognitive load, information complexity, and metacognitive monitoring.
    \item \textbf{Agentic:} Needs related to balancing automation with user autonomy, ownership, and initiative.
    \item \textbf{Emotional:} Needs related to managing motivation, anxiety, psychological safety, and social connection.
    \item \textbf{Behavioral:} Needs related to sustaining active participation, effort, and productive workflow habits in physical or digital environments.
\end{itemize}

\begin{figure}[htbp]
    \centering
    \includegraphics[width=\columnwidth]{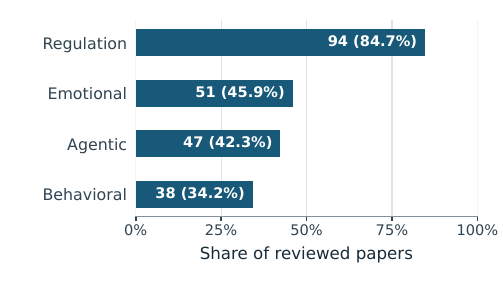}
    \caption{Distribution of papers addressing each interaction need (multi-label coding across 111 papers). Regulation needs are the most prominent (94 papers), followed by Emotional (51), Agentic (47), and Behavioral (38) needs.}
    \Description{Four horizontal bars show the share of the 111 multi-label coded papers that address each need: Regulation (94 papers, 84.7\%), Emotional (51, 45.9\%), Agentic (47, 42.3\%), and Behavioral (38, 34.2\%).}
    \label{fig:needs-chart}
\end{figure}

As shown in Figure~\ref{fig:needs-chart}, Regulation needs constitute the most frequently addressed dimension in our corpus, reflecting the field's focus on cognitive scaffolding. Emotional and Agentic needs also receive significant attention, highlighting the shift towards supporting holistic learner experiences.

By pivoting our analysis around these needs, we move beyond a catalog of technologies to reveal how different modalities are strategically deployed to solve specific human problems for different stakeholders.

\subsection{Annotation and Coding}
To ensure the reliability and granularity of our analysis, two authors independently annotated the pre-defined attributes across the entire corpus. We employed a hybrid coding strategy that combines deductive and inductive approaches:
\begin{itemize}
\item \textbf{Pre-defined Attributes (Deductive):} For Stakeholders (Who), Primary Input and Output Modalities (How, Layer 1), and Interaction Needs (Why), we applied the fixed categories defined in the preceding subsections. Stakeholders, Output Modalities, and Interaction Needs were coded as binary attributes, while Primary Input was coded as a mutually exclusive categorical variable.
\item \textbf{Flexible Tags (Inductive):} For the specific interaction mechanisms (How, Layer 2, i.e., the recurring interaction patterns described above), we utilized an open-coding approach in which tags emerge bottom-up from the data. Two coders open-coded UI primitives in a 40-paper seed set, then consolidated them through affinity diagramming into 21 tags with definitions and decision rules (Table~\ref{tab:layer2_codebook}). Differences in mechanism tag definitions and assignments were resolved through discussion to reach consensus.
\end{itemize}
Reliability statistics were calculated over 11 binary attributes comprising two Stakeholder attributes, four Interaction Need attributes, and five Output Modality attributes. Across all 111 papers and 1{,}221 binary coding decisions, the two coders reached 89.43\% observed agreement (Cohen's $\kappa$ = 0.79); remaining discrepancies were resolved through discussion to reach consensus. For the inductive Layer-2 mechanisms, both coders independently applied the frozen codebook to all 111 papers, reaching a pooled Cohen's $\kappa$ = 0.88 (per tag 0.65--1.00). The three tags below 0.70 received sharper decision rules. Table~\ref{tab:why_mechanism_matrix} presents the relationship between the 21 tags and four needs as well as two stakeholder groups. In addition, to ground our cross-cutting analysis of evaluation practices and persistent gaps in Section~\ref{sec:discussion}, we coded seven auxiliary paper-reported descriptors; Table~\ref{tab:corpus_descriptors} details their operational definitions, coding rules, and explicit exclusion boundaries. One author extracted the descriptors and a second author verified all entries against the source papers, resolving ambiguities through discussion.

\begin{table*}[t]
\caption{Needs-to-Mechanism design-space matrix across the $n=111$ reviewed papers (multi-label coding). Cells report paper-level co-occurrence between theory-derived \textit{Why} needs, \textit{Who} stakeholders, and Layer-2 \textit{How} mechanisms ($\kappa=0.88$; $^*$ marks tags with $\kappa<0.70$ whose decision rules were sharpened). Bold values denote each mechanism's home need family (Sections~\ref{sec:regulation}--\ref{sec:behavioral}). Tags and needs were coded independently, so a tag's count under its home need can be lower than its total. Abbreviations: Reg = Regulation, Ag = Agentic, Emo = Emotional, Beh = Behavioral; Lrn = Learner, Edu = Educator.}
\label{tab:why_mechanism_matrix}
\Description{A 21-row cross-tabulation matrix across 111 papers mapping 21 Layer-2 mechanisms to four Why needs (Regulation 94, Agentic 47, Emotional 51, Behavioral 38) and two stakeholder groups (Learner 95, Educator 41). E1a leads overall at 36 papers (32.4 percent), followed by R1a and R4a at 31 each (27.9 percent).}

\centering
\small
\setlength{\tabcolsep}{3pt}
\renewcommand{\arraystretch}{1.15}
\begin{tabular*}{\textwidth}{@{\extracolsep{\fill}}ll
  >{\raggedright\arraybackslash}p{0.42\textwidth}r
  *{4}{c} !{\hspace{3pt}} *{2}{c}@{}}
\toprule
& & & &
\multicolumn{4}{c}{\textbf{\textit{Why} Needs}} &
\multicolumn{2}{c}{\textbf{Stakeholders}} \\
\cmidrule(lr){5-8}\cmidrule(lr){9-10}
\textbf{Tag} & \textbf{Family} & \textbf{Interaction Mechanism} &
\shortstack[r]{\textbf{Total}\\($n=111$)} &
\shortstack{\textbf{Reg}\\(94)} &
\shortstack{\textbf{Ag}\\(47)} &
\shortstack{\textbf{Emo}\\(51)} &
\shortstack{\textbf{Beh}\\(38)} &
\shortstack{\textbf{Lrn}\\(95)} &
\shortstack{\textbf{Edu}\\(41)} \\
\midrule
R1a & Reg. & Planning-First Workflow & 31 (27.9\%) & \textbf{31} & 12 & 12 & 12 & 29 & 8 \\
R1b & Reg. & Deliberate Friction & 2 (1.8\%) & \textbf{2} & 2 & 0 & 1 & 2 & 1 \\
R1c & Reg. & Metacognitive Self-Reflection & 25 (22.5\%) & \textbf{24} & 10 & 14 & 8 & 25 & 7 \\
R2a & Reg. & Learner--LLM Co-Decomposition & 6 (5.4\%) & \textbf{5} & 5 & 2 & 1 & 5 & 3 \\
R2b & Reg. & Structuring Videos and Interaction Logs & 18 (16.2\%) & \textbf{15} & 7 & 4 & 3 & 12 & 11 \\
R3a & Reg. & Multimodal Dual Coding & 20 (18.0\%) & \textbf{18} & 4 & 11 & 11 & 18 & 8 \\
R4a & Reg. & Informational Constraints \& Constrained Direct Manipulation & 31 (27.9\%) & \textbf{31} & 15 & 8 & 4 & 20 & 17 \\
\midrule
A1a & Ag. & Teachable Agents & 7 (6.3\%) & 6 & \textbf{5} & 1 & 3 & 6 & 1 \\
A1b$^*$ & Ag. & Structural Authorship & 13 (11.7\%) & 12 & \textbf{11} & 3 & 2 & 6 & 8 \\
A2a & Ag. & Co-Creation through Iterative Decision-Making & 24 (21.6\%) & 18 & \textbf{23} & 11 & 4 & 22 & 9 \\
A2b & Ag. & Grounding AI in Personalized Experience & 9 (8.1\%) & 7 & \textbf{6} & 4 & 6 & 9 & 0 \\
\midrule
E1a & Emo. & Non-Judgmental Buffer & 36 (32.4\%) & 28 & 11 & \textbf{34} & 12 & 36 & 5 \\
E1b & Emo. & Ideal Self & 2 (1.8\%) & 1 & 0 & \textbf{2} & 1 & 2 & 0 \\
E1c$^*$ & Emo. & Virtual Peers and Simulated Social Presence & 6 (5.4\%) & 4 & 1 & \textbf{5} & 2 & 6 & 2 \\
E2a & Emo. & Facilitating Family Learning & 6 (5.4\%) & 5 & 1 & \textbf{5} & 4 & 6 & 5 \\
E2b & Emo. & Promoting Peer Collaboration & 6 (5.4\%) & 5 & 3 & \textbf{4} & 1 & 6 & 2 \\
\midrule
B1a & Beh. & Transforming Daily Moments & 5 (4.5\%) & 3 & 3 & 2 & \textbf{5} & 5 & 0 \\
B1b & Beh. & Simulating Physicality and Craft & 16 (14.4\%) & 13 & 2 & 10 & \textbf{15} & 15 & 8 \\
B2a$^*$ & Beh. & Visualizing Effort for Habit Formation & 8 (7.2\%) & 8 & 1 & 2 & \textbf{7} & 7 & 2 \\
B2b & Beh. & Generative Gamification and Continuous Engagement & 8 (7.2\%) & 8 & 3 & 5 & \textbf{6} & 7 & 2 \\
B2c & Beh. & Mobilizing the Learning Ecosystem & 9 (8.1\%) & 7 & 0 & 9 & \textbf{7} & 8 & 8 \\
\bottomrule
\end{tabular*}%

\end{table*}

\begin{table}[t]
\caption{Operational definitions of paper-reported descriptors analyzed in Section~\ref{sec:discussion} (binary over $n=111$ unless noted).}
\label{tab:corpus_descriptors}
\Description{A seven-row table defining the study and system descriptors analyzed in Section~\ref{sec:discussion}: evaluation duration, proprietary API usage, RAG grounding, privacy reporting, advanced learners, path adaptation, and real-time dual-role loops.}

\centering
\small
\setlength{\tabcolsep}{3.5pt}
\renewcommand{\arraystretch}{1.12}

\begin{tabularx}{\columnwidth}{@{}
  >{\raggedright\arraybackslash}p{0.31\columnwidth}
  >{\raggedright\arraybackslash}X
  @{}}
\toprule
\textbf{Variable (Sec.)} & \textbf{Coding Rule and Boundary} \\
\midrule

Eval.\ Duration\newline (\S\ref{sec:disc_novelty})
  & 3-way mutually exclusive ($n=111$):
    \textit{Continuous monitoring} ($\ge 1$~wk sustained deployment;
    prioritized if paired with retest);
    \textit{Delayed retest} ($<1$~wk exposure plus post-delay retention test);
    \textit{Short-term} ($<1$~wk without delayed retest). \\

\addlinespace[2pt]
Proprietary API\newline (\S\ref{sec:disc_blackbox})
  & Core generation invokes any closed-source commercial API
    (including hybrid setups with open/local models), vs.\ exclusively
    open-weight or local models. \\

\addlinespace[2pt]
RAG Grounding\newline (\S\ref{sec:disc_blackbox})
  & Explicitly reports retrieval-augmented generation, i.e., inference-time
    retrieval over an external reference corpus; excludes static prompt
    stuffing or fine-tuning alone. \\

\addlinespace[2pt]
Privacy Report\newline (\S\ref{sec:disc_blackbox})
  & Explicitly reports technical or governance data protections
    (e.g., de-identification, pixelation, zero-retention APIs);
    excludes routine IRB/consent statements. \\

\addlinespace[2pt]
Advanced Learners\newline (\S\ref{sec:disc_beginner})
  & Explicitly targets or evaluates learners with prior domain expertise
    (advanced courses, practitioners, or high-proficiency strata);
    excludes novices in college convenience samples. \\

\addlinespace[2pt]
Path Adaptation\newline (\S\ref{sec:disc_personalization})
  & GenAI dynamically selects, re-orders, or branches task sequences
    across a trajectory; excludes within-task re-theming or fixed
    rule-based sequences. \\

\addlinespace[2pt]
Real-Time Loop\newline (\S\ref{sec:disc_ecosystem})
  & Binary over dual-role papers ($n=25$): live learner--AI activity signals
    educators and educator actions synchronously steer AI scaffolding;
    excludes pre-configuration or post-hoc dashboards. \\

\bottomrule
\end{tabularx}%

\end{table}

Based on this classification, we organize the remainder of this survey around the four Interaction Needs (Why). We adopt this structure because the pedagogical goal determines which stakeholders are involved (Who) and how interfaces are orchestrated (How). Each of the following sections addresses one need, detailing how its stakeholders and interface mechanisms respond to it. We begin our analysis in Section~\ref{sec:regulation} with \textit{Regulation Needs}, addressing the cognitive challenges of managing information and monitoring learning processes in GenAI environments, followed by Agentic (Section~\ref{sec:agentic}), Emotional (Section~\ref{sec:emotional}), and Behavioral needs (Section~\ref{sec:behavioral}) in subsequent sections. Each mechanism heading in Sections~\ref{sec:regulation}--\ref{sec:behavioral} gives its tag code and the number of papers coded with it (Table~\ref{tab:why_mechanism_matrix}).

\section{Regulation Needs}
\label{sec:regulation}

Regulation Needs, referring to stakeholders’ ability to plan, monitor, and evaluate learning, deploy cognitive strategies, and regulate attention and effort, align with the SRL view of cognition as an active, self-regulated process~\cite{fredricks2004school, zimmerman2002becoming}. Among the reviewed papers, regulation needs were the most pervasive. The stochastic nature of LLMs creates uncertainty, while their ability to generate large volumes of content can lead to cognitive overload or passive reliance~\cite{DBoxMaWZMW25, StuGPTVizChenWXSLZQ25, BreakingZhangSA25}. In \textit{HistoChat}, students given excessive output noted that ``it feels like there’s nothing left to think about''~\cite{HistoChatKhatiwadaCNGM25}.

\subsection{Cognitive Scaffolding: Enforcing Planning and Reflection}

\noindent
\textbf{Planning-First Workflow (R1a, 31 papers).}
Rather than allowing immediate solution generation, reviewed interfaces enforce a ``planning-first'' workflow. For instance, the \textit{AIMS} system~\cite{PlanPhungCWSB25} introduces a coding environment where students must explicitly request ``Planning Hints'' before accessing ``Debugging'' or ``Optimization'' support. Empirical results show that engaging with these planning scaffolds was associated with higher grades, suggesting that regulating the \textit{order} of assistance is as critical as the assistance itself.

\noindent
\textbf{Deliberate Friction (R1b, 2 papers).}
The \textit{Prompt Machine} system~\cite{PromptLindrupJWBRN25} introduces deliberate friction by printing outputs on thermal paper so students cannot copy-paste them directly. The system requires students to interact with physical prompt cubes before outputting results via a thermal printer. Such an analog-to-digital-to-analog workflow prevents the use of AI as a shortcut for immediate submission.

\noindent
\textbf{Metacognitive Self-Reflection (R1c, 25 papers).}
The planning-first pattern also extends from task-level planning to higher-order metacognitive awareness. \textit{OLiMent}~\cite{OLiMentYuanFLK25} and \textit{GLITTER}~\cite{GLITTERPengYZL25} both leverage GenAI to support self-reflection, requiring students to maintain an Open Learner Model or generate reflection reports actively. Similarly, Kazemitabaar et al.~\cite{ExploringKazemitabaarHSHG25} add step-by-step checks around AI-generated code, requiring learners to read, explain, or verify code before using it. By shifting users from passive content consumers to active participants in shaping their own learning process, these interfaces augment rather than replace metacognitive regulation.

\subsection{Visual Decomposition: Structuring Complexity and Hidden Processes}
When stakeholders face high-dimensional data, such as long instructional videos or class-level interaction logs, raw text output from GenAI is often insufficient to manage cognitive load. Here, the primary design strategy is \textit{visual decomposition}, in which generative models transform complex information into structured, interactive visual representations.

\noindent
\textbf{Learner--LLM Co-Decomposition (R2a, 6 papers).}
In algorithmic problem solving, \textit{DBox}~\cite{DBoxMaWZMW25} addresses the tendency of students to bypass problem decomposition. Instead of generating code directly, the system enforces a ``Learner--LLM Co-Decomposition'' process, where the interface visualizes the solution as an interactive \textit{Step Tree}. This visual structure forces users to externalize their logic before implementation, reducing the cognitive gap between abstract thought and syntax.

\noindent
\textbf{Structuring Videos and Interaction Logs (R2b, 18 papers).}
For educators, the challenge lies in regulating the invisible dynamics of learner--AI interaction. For example, \textit{StuGPTViz}~\cite{StuGPTVizChenWXSLZQ25} transforms fragmented student chat logs into a visual \textit{Interaction Tree}. Other systems apply similar decomposition principles across domains;  \textit{NoteIt}~\cite{NoteItZhaoJZCCDJQQN25} decomposes linear videos into hierarchical notes, while \textit{Tailor-Mind}~\cite{FineGaoLSLYLSZWC25} and \textit{VizChat}~\cite{VizChatYanZEJALGM24} integrate GenAI with visualization dashboards to simplify complex learning analytics.

\subsection{Multimodal Dual Coding: Optimizing Cognitive Efficiency}

While decomposition handles structure, the processing of information itself benefits from multimodal dual coding (R3a, 20 papers)~\cite{clark1991dual}.

In the context of language acquisition and content retention, systems utilize GenAI to create visual anchors that reinforce textual information. \textit{RetAssist}~\cite{RetAssistChenLH0MZP24} supports vocabulary learners by automatically converting textual stories into context-aligned, coherent images. Similarly, Attygalle et al.~\cite{TextToImageAttygalleKQCG25} leverage text-to-image models to externalize keyword-method mnemonics, improving foreign-language vocabulary recall.

Beyond retention, dual coding is essential for bridging the semantic gap in complex data analysis and abstract conceptualization. For instance, Christie et al.'s framework~\cite{AnChristieRLCTA25} generates function plots in sync with the tutor--student conversation, letting students map symbolic algebra to its graphical form. Other systems employ multimodal representations in varied contexts; for example, \textit{NoteIt}~\cite{NoteItZhaoJZCCDJQQN25} converts fleeting video streams into static, structured multimodal notes for easier review, while \textit{VizChat}~\cite{VizChatYanZEJALGM24} pairs visualization dashboards with natural language explanations to prevent cognitive overload.

\subsection{Auditing and Verification: Controlling Outcome Quality}
The final regulatory dimension concerns uncertainty in AI-generated outputs. To address risks such as hallucination and misalignment, many systems adopt \textit{human-in-the-loop} interaction models that position users as active auditors rather than passive recipients.

\noindent
\textbf{Informational Constraints \& Constrained Direct Manipulation (R4a, 31 papers).}
At the system level, this regulation often begins with \textit{informational constraints} implemented through retrieval-augmented generation (RAG). Systems such as \textit{GLITTER}~\cite{GLITTERPengYZL25}, \textit{HiTA}~\cite{HiTALiuHSW24}, and Maiti and Goel's RAG-grounded \textit{Jill Watson} partner~\cite{CanMaitiG25} limit generation to verified repositories or course-specific materials. Beyond textual responses, these systems also employ visualization techniques such as visual highlighting and decision tree displays to facilitate traceability, allowing students and educators to easily map generated content back to original references. By constraining what the model can access, these designs provide a more reliable basis for subsequent human verification.

At the interface level, regulation is further achieved by shifting from open-ended prompting to \textit{constrained direct manipulation}. Free-form chat interfaces impose substantial cognitive load in complex tasks such as curriculum design. Replacing chat with predefined actions, structured tables, and parameterized controls narrows the output space and enables educators to guide generation with greater precision. For example, \textit{LessonPlanner}~\cite{LessonPlannerFanCWP24} encodes \citeauthor{gagne1996conditions}’s Nine Events of Instruction~\cite{gagne1996conditions} directly into UI components, ensuring that generated content adheres to explicit pedagogical structure while reducing user effort.

Constrained interaction is also vital in learner-facing systems, where constraints scaffold inquiry rather than ensure accuracy. In creative learning contexts, \textit{StoryPrompt}~\cite{StoryPromptFanCHYM0L24} replaces free-form chat with image-based structured storyboards and visual cues using image models such as Stable Diffusion. Other tools constrain input in similar ways, such as preset parameter controls for educators~\cite{DesigningFarajiTMMK25} and modular storyboards for learners (\textit{ChatScratch}~\cite{ChatScratchChenXCSWS24}).

In summary, regulation comes from controlling when and how users receive AI-generated content: gating its order (R1a, R1b), prompting reflection (R1c), externalizing structure (R2a, R2b), pairing representations (R3a), and bounding the knowledge space (R4a).

\section{Agentic Needs}
\label{sec:agentic}

Agentic needs concern stakeholders’ sense of autonomy, competence, and control: learners over their learning process and educators over their instructional design. Theoretically, this dimension is grounded in SDT, which argues that autonomy and competence are basic psychological needs that support high-quality motivation and engagement~\cite{ryan2000selfdetermination}. This need corresponds to \textit{agentic engagement}, in which learners proactively shape instruction by expressing preferences, asking questions, and offering input~\cite{reeve2011agency}.

\subsection{Epistemic Ownership: The Human as Architect}
\label{sec:epistemic_ownership}

We observe that many text-based tools avoid one-shot answer generation by changing what role the AI plays.

\noindent
\textbf{Teachable Agents (A1a, 7 papers).}
To disrupt the passive consumption inherent in the oracle paradigm, recent systems have inverted the roles, positioning AI as a tutee and the learner as the teacher. For instance, \textit{HypoCompass}~\cite{HowMaSKW24} requires students to identify errors in the AI's reasoning. Similarly, \textit{TeachYou}~\cite{TeachJinLSK24} has learners teach an LLM-based tutee. By shifting the responsibility for diagnosis and explanation to the learner, these systems transform errors into learning opportunities.

\noindent
\textbf{Structural Authorship (A1b, 13 papers).}
Beyond diagnosing errors, agency is secured when the user defines the logical framework while the AI handles the granular implementation. \textit{DBox}~\cite{DBoxMaWZMW25} exemplifies this by employing a learner-led decomposition strategy: students must explicitly construct the problem-solving tree and logic flow before the AI generates the corresponding code. In its study, learners reported a stronger sense of achievement with \textit{DBox} than with the baseline. Similarly, \textit{ChatScratch}~\cite{ChatScratchChenXCSWS24} allows users to dictate logical flow through modular inputs, and Neshaei et al.~\cite{EnhancingNeshaeiRSW24} provide AI-generated review suggestions while keeping learners as the primary authors of peer feedback. \textit{ReadingQuizMaker}~\cite{ReadingQuizMakerLuFH0W23} lets educators select source passages and edit generated quiz items rather than accepting raw output.

\subsection{Creative Ownership: The Human as Creator}
\label{sec:creative_ownership}

While epistemic ownership focuses on the logic of the process, creative ownership concerns the learner's relationship with the final outcome.

\noindent
\textbf{Co-Creation through Iterative Decision-Making (A2a, 24 papers).}
The most direct evidence of ownership lies in the learner's ability to shape the trajectory of the creative product. Systems like \textit{StoryPrompt}~\cite{StoryPromptFanCHYM0L24} exemplify this by combining narrative structure planning with image-based improvisational storytelling. In this setup, elementary students do not merely request a story; they co-create comics and narratives by making structural decisions while the AI generates the textual and visual details.

\noindent
\textbf{Grounding AI in Personalized Experience (A2b, 9 papers).}
Several systems require learners to provide their own input, such as sketches, photos, or voice recordings. This requirement allows AI to build learning material directly from the learner's own artifacts, ensuring that the AI's output is closely aligned with the learner's unique identity and reality. \textit{UbiLearn}~\cite{UbiLearnArakawaNY25} demonstrates this by capturing learners' real-world conversation fragments as the source material for learning. Similarly, \textit{Oak Story}~\cite{OakChengZXHYHZSPRC25} grounds narrative output in human-led choices through an Augmented Reality (AR) interface, while Tumedei et al.~\cite{FromTumedeiCNP25} require learners to provide pre-generative seeds through physical drawing, forcing the AI to build upon the child's aesthetic intent.

In both forms of ownership, agency is preserved by reserving the structural decision for the human and delegating instantiation to the AI, so that the final artifact remains an extension of the learner's own experience rather than generic output.

\section{Emotional Needs}
\label{sec:emotional}

Beyond cognitive regulation and agentic control, learning is deeply shaped by emotion. Fredricks et al. frame this as emotional engagement: learners' affective reactions to teachers, peers, and academic work, which shape their willingness to invest in learning~\cite{fredricks2004school}. Many educational GenAI tools adopt a companion role to shape learners' emotional engagement~\cite{EmoEdenTangCCCCDYS24}. Social presence theory further suggests that a key goal of online learning is to make learners feel that someone is truly there, and this heightened sense of presence is also what many GenAI systems aim to achieve through companion-like interface design~\cite{lowenthal2010evolution}.

\subsection{The Artificial Partner: From Psychological Safety to Companionship} \label{sec:artificial_partner}

Learning performative skills, such as speaking a language or giving a public presentation, often involves heightened social anxiety and vulnerability~\cite{horwitz1986foreign, chen2019does}. GenAI interfaces respond to these challenges through three recurring mechanisms.

\noindent
\textbf{The Non-Judgmental Buffer (E1a, 36 papers).}
For novice learners, the primary emotional need is the reduction of anxiety. In language learning, \textit{KELLY}~\cite{SupportingHeGYCSM25} leverages the non-human nature of GenAI to provide a voice-based practice environment free from social evaluation. Similarly, \textit{Language Urban Odyssey (LUO)}~\cite{UnlockingZhaoPCZDWHW25} places non-player characters (NPCs) driven by LLM scripts in Minecraft to reduce students' communication anxiety. Other tools use empathetic prompting, such as the Communicative Language Teaching (CLT)-based system of He et al.~\cite{DesigningHeMC24}, to further encourage uninhibited practice.

\noindent
\textbf{The Ideal Self (E1b, 2 papers).}
Beyond anxiety reduction, some systems actively cultivate self-efficacy by helping learners visualize future competence. \textit{FakeForward}~\cite{FakeForwardClarkeXZDMBL23} uses deepfake techniques to generate videos in which learners appear to perform successfully in public speaking scenarios. By making future success perceptible, the system strengthens confidence and reframes performance anxiety as achievable growth.

\noindent
\textbf{Virtual Peers and Simulated Social Presence (E1c, 6 papers).}
In asynchronous learning contexts, emotional needs often center on companionship and motivation. \textit{Generative Co-Learners}~\cite{GenerativeWangWLBC25} introduces AI-generated peers that ask questions and react to content, creating a sense of shared learning activity. A related strategy uses culturally familiar interaction formats. \textit{ClassComet}~\cite{ClassCometJiAZ25} employs \textit{danmaku} (bullet comments) to transform solitary video viewing into a perceived communal experience. Extending this idea to other populations, \textit{Signmaku}~\cite{TowardsChenCSKSMAWH24} adapts the approach for Deaf and Hard-of-Hearing learners to balance social presence with reduced pressure. Across these systems, AI simulates a social atmosphere rather than replacing real peers.

\subsection{Social Glue: Mediating Human Connection} \label{sec:social_glues}

While Section~\ref{sec:artificial_partner} discussed AI as a partner that simulates social presence, a parallel design goal is to use AI as a mediator to deepen authentic human-to-human connections.

\noindent
\textbf{Facilitating Family Learning (E2a, 6 papers).}
Parents frequently face barriers to engaging with their children’s digital learning, including limited time and pedagogical uncertainty. \textit{eaSEL}~\cite{eaSELShenCFS25} addresses this by detecting teachable moments in children’s media and generating conversation prompts for parents, lowering the effort required to initiate meaningful discussion. Similarly, \textit{CharacterCritique}~\cite{CharacterCritiqueWangPJZC0LHZSQ25} uses AI characters to pose open-ended questions that support critical dialogue. In both cases, GenAI reduces social friction and enables parents to adopt a supportive, rather than directive, role.

\noindent
\textbf{Promoting Peer Collaboration (E2b, 6 papers).}
In collaborative learning, emotional dynamics strongly influence group effectiveness. \textit{Jigsaw Agent}~\cite{PiecingDohertyPBZDBPH25} introduces an LLM-based agent that monitors group interaction during collaborative tasks and intervenes to encourage balanced participation and respectful communication. Rather than contributing domain knowledge, the agent regulates social dynamics. Empirical findings show reduced self-reported social loafing and more positive interaction patterns, highlighting the role of GenAI as an emotional and relational moderator that sustains productive collaboration. Whereas family-facing tools aim to build closeness between parents and children, peer-facing tools aim to keep group communication psychologically safe.

\section{Behavioral Needs} \label{sec:behavioral}

While regulation, agentic, and emotional needs address internal states, education ultimately requires \textit{action} through active behavioral engagement and self-regulated learning~\cite{fredricks2004school, zimmerman2002becoming}. To move beyond the sedentary, screen-bound nature of text-based chat tools, modern GenAI interfaces use intentional interaction design to foster active participation in learners' everyday routines.

\subsection{Embodied and Ubiquitous Interaction: Beyond the Screen} \label{sec:embodied}

The first dimension of behavioral support centers on \textbf{embodiment} and \textbf{ubiquity}: shifting AI interaction beyond the desktop into learners’ physical surroundings. This approach supports learning during otherwise underutilized moments (e.g., commuting) and enables skill development that relies on sensorimotor engagement rather than abstract reasoning alone.

\noindent
\textbf{Transforming Daily Moments (B1a, 5 papers).}
Conventional mobile learning often competes with other smartphone demands, leading to fragmented attention. \textit{AiGet}~\cite{AiGetCaiJKC0HH25} reconfigures this dynamic by embedding a proactive GenAI assistant in AR smart glasses. Using gaze and environmental context to surface brief learning prompts during low-demand activities such as walking, \textit{AiGet} shifts the behavioral trigger from user-initiated search to environment-driven prompts and expands the when and where of learning actions.

\noindent
\textbf{Simulating Physicality and Craft (B1b, 16 papers).}
For domains that involve manual skill and artistic practice, text-based guidance is often inadequate. \textit{SandTouch}~\cite{SandTouchLiuRFLHW0025} combines GenAI with virtual reality (VR) to simulate the embodied experience of sand painting, including tactile dynamics and auditory feedback, with AI that interprets users' gestures and gives real-time guidance. Similar approaches in ceramics learning~\cite{ReshapingJiHE25}, VR-based dermatological inspection using diffusion-generated skin lesions~\cite{InteractivePielageSMR25}, and adaptive guitar practice combining multimodal tracking with ChatGPT feedback in \textit{FretMate}~\cite{FretMateShuSCOCS25} pair tracked physical actions with real-time visual or verbal feedback.

\subsection{Sustaining Engagement: From Behavior to Habit} \label{sec:sustaining_engagement}

Many educational systems struggle with long-term engagement due to static content and limited feedback on effort. GenAI-based designs address this challenge by supporting habit formation through behavioral visualization and by sustaining engagement via generative interaction loops.

\noindent
\textbf{Visualizing Effort for Habit Formation (B2a, 8 papers).}
A significant obstacle to self-regulated learning is the invisibility of one’s own behavioral patterns. For example, \textit{MILESTONES}~\cite{MILESTONESChaudhuryHKDDC25} addresses this by transforming activity logs into interpretable visualizations, such as ``Time Pulse'' representations of learning sessions.

\noindent
\textbf{Generative Gamification and Continuous Engagement (B2b, 8 papers).}
GenAI also enables forms of \textit{generative gamification}, in which learning tasks are dynamically created rather than pre-scripted. \textit{LUO}~\cite{UnlockingZhaoPCZDWHW25}, for example, embeds language learning within an open-ended Minecraft environment populated by LLM-driven characters. Related systems such as \textit{Cracking Aegis}~\cite{CrackingFuLYNL25} use adversarial game structures powered by LLMs to maintain challenge and replayability. By continuously adapting to learner actions, these systems aim to sustain a state of flow, as in \textit{Breaking the News}~\cite{BreakingTangSN0SL25}.

\noindent
\textbf{Mobilizing the Learning Ecosystem (B2c, 9 papers).}
Sustained behavioral change is often reinforced through social support. Several GenAI systems extend beyond the individual learner to engage parents, caregivers, and educators. \textit{BrickSmart}~\cite{BrickSmartLiuZZWZXNZX25} supports parent–child block play by generating personalized spatial language prompts, enabling caregivers without formal training to participate actively. Similarly, \textit{EMooly}~\cite{EMoolyLyuLATZKZ24} involves caregivers in social-emotional learning for autistic children through personalized stories and real-time feedback. By lowering participation barriers for non-experts, these systems embed learning behaviors within broader social routines.

Taken together, these approaches move GenAI beyond passive, screen-bound interactions. They embed learning into learners' physical environments and social routines, aiming to turn sporadic interactions into sustained habits.

\section{Discussion and Research Agenda}
\label{sec:discussion}

This section discusses several interconnected challenges that constrain current GenAI-based educational systems.

\subsection{Novelty Bubbles and Long-Term Uncertainty}
\label{sec:disc_novelty}

Our review exposes a structural weakness in how GenAI-based educational systems are currently evaluated: a strong bias toward short-term studies. Among the 111 papers included in our review, all included some form of human-subject or case-based evaluation. However, a temporal breakdown reveals that 82 papers (73.9\%) did not include any long-term component, that is, neither sustained use of at least one week nor a delayed retention test. They instead relied on feedback collected within a single session or over a few days. This emphasis signals uncertainty about long-term outcomes, as such evaluations capture initial reactions and cannot reveal how learning behaviors evolve as novelty fades. To surface these longer-term dynamics, we examine the subset of studies that incorporated temporal depth, distinguishing between continuous monitoring designs (22 papers, 19.8\%) and retest designs (7 papers, 6.3\%).

\noindent
\textbf{Continuous Monitoring and False Prosperity.}
Studies using continuous monitoring tracked learner interaction over extended periods, ranging from one week to multiple academic terms. Although continuous-monitoring studies generally report positive outcomes, longitudinal evidence reveals a more nuanced pattern. In two studies, high initial engagement gave way to declining interaction quality as learners shifted from exploration to efficiency-oriented behavior, consistent with the novelty effect. For example, students gradually skipped reflective follow-up prompts in Liu et al.~\cite{UnderstandingLiuHSKW25} and shifted from higher-level optimization to surface-level debugging as coursework intensified in Phung et al.~\cite{PlanPhungCWSB25}. Beyond these two cases, the absence of reported engagement decay or negative sentiment in most reviewed papers may reflect \textit{false prosperity}, an artifact of evaluating short-term use as if it reflected long-term motivation. From an \textbf{SDT} perspective, early participation is often driven by external or situational factors, such as mandated study participation or initial novelty, rather than autonomous, internalized value~\cite{ryan2000selfdetermination}. Consequently, existing assessments lack discussion of negative emotional experiences, like repetition fatigue or frustration. Without design and evaluation for sustained use, such systems may drift toward short-term efficiency rather than sustained, deeper learning.

\noindent
\textbf{The Retention Gap.}
Studies employing retest designs (e.g.,~\cite{ScientificChengGRRSXLVLWC24, FakeForwardClarkeXZDMBL23, VocabEncounterArakawaYK22}) offer a partial counterpoint by examining delayed learning outcomes. These works report gains in knowledge retention, suggesting that learners can benefit from GenAI-supported systems. However, they primarily focus on competence outcomes rather than usage behavior. This creates a gap in the evidence base. While learning gains are documented, it remains unclear whether learners will continue to engage with these systems once novelty fades and external study constraints are removed.

\aptLtoX{\begin{newframed}
\noindent
\textbf{\large Future Agenda 1: From Novelty to Sustainability}

To address this limitation, we argue that educational AI must move beyond snapshot evaluations that capture only initial enthusiasm. Future research should adopt longitudinal behavioral inquiry that prioritizes voluntary use as a primary outcome. For example, systems with a \textit{Planning-First Workflow} (R1a) or \textit{Deliberate Friction} (R1b) can log how often learners request, bypass, or skip gated help over weeks. Similarly, \textit{Metacognitive Self-Reflection} (R1c) prompts can track skip rates. These are the behaviors that declined in the semester-long studies above. Finally, surfacing these traces as effort timelines (\textit{Visualizing Effort for Habit Formation}, B2a) makes temporal dynamics visible to learners and researchers alike, rather than obscuring them with short-term metrics.

\end{newframed}}{\begin{framed}
\noindent
\textbf{\large Future Agenda 1: From Novelty to Sustainability}

To address this limitation, we argue that educational AI must move beyond snapshot evaluations that capture only initial enthusiasm. Future research should adopt longitudinal behavioral inquiry that prioritizes voluntary use as a primary outcome. For example, systems with a \textit{Planning-First Workflow} (R1a) or \textit{Deliberate Friction} (R1b) can log how often learners request, bypass, or skip gated help over weeks. Similarly, \textit{Metacognitive Self-Reflection} (R1c) prompts can track skip rates. These are the behaviors that declined in the semester-long studies above. Finally, surfacing these traces as effort timelines (\textit{Visualizing Effort for Habit Formation}, B2a) makes temporal dynamics visible to learners and researchers alike, rather than obscuring them with short-term metrics.

\end{framed}}

\subsection{The Black Box Dilemma: Privacy Reporting, Reliability, and the Evaluation Gap}
\label{sec:disc_blackbox}

\noindent
\textbf{Model Monoculture and the Privacy Reporting Gap.}
Our analysis reveals a strong reliance on a small set of closed-source commercial models. Among the 111 reviewed papers, 104 (93.7\%) used proprietary APIs, most commonly from the GPT family. This concentration can create a black-box dependency whose data practices are often not reported. Despite extended or repeated deployments, only five studies explicitly reported concrete privacy protections, such as facial pixelation~\cite{ConversateDaryantoDWSKR25}, de-identification~\cite{ELLMAPanKWP25}, or guarantees against training on user data~\cite{CrackingFuLYNL25}. Reporting on how teacher-authored materials, assessments, and student interaction traces are protected is therefore limited. The reliance on high-performing proprietary models leaves unresolved questions of data governance and long-term exposure.

\noindent
\textbf{The Fragility of Factual Grounding.}
Beyond privacy reporting, we identify a methodological gap in ensuring factual reliability. Although RAG is an established grounding strategy, only 19 of the reviewed papers (17.1\%) explicitly state that they implemented it. The majority relied on direct model inference, making factual verification an explicit design concern. Notably, in many non-RAG systems, authors attempted to mitigate this by introducing \textit{expert-in-the-loop} protocols, in which teachers or researchers monitored interactions in real time to correct inaccuracies~\cite{HistoChatKhatiwadaCNGM25}. However, this manual verification introduces higher costs. Possible solutions include positioning the model as a teachable agent, as mentioned in Section~\ref{sec:agentic} (\textit{Teachable Agents}, A1a), or using a forum-style presentation to reduce the impact of erroneous knowledge through collaborative student discussions~\cite{FromPozdniakovBPKBSK25}.

\noindent
\textbf{The Evaluation Gap: Plausibility Versus Truth.}
Finally, we interpret the reliance on subjective indicators, like user satisfaction or perceived helpfulness, as a possible misalignment. Such metrics can conflate plausibility with correctness. Prior work shows that fluent and well-structured explanations are often judged as more accurate, regardless of their factual validity~\citep{reber1999effects}. Because generative models are optimized for producing fluent text, evaluations based on perceived quality risk overstating pedagogical value while masking misconceptions~\citep{deslauriers2019measuring}. Without objective checks, systems that are persuasive but incorrect may be misclassified as effective.

\aptLtoX{\begin{newframed}
\noindent
\textbf{\large Future Agenda 2: Designing for Privacy and Reliability in GenAI-Based Education}

Drawing on the observed privacy reporting and reliability gaps, future work should move beyond capability-driven prototypes toward educational systems that make data handling and reliability explicit design concerns (e.g., clearly specifying what data are collected). In parallel, reliability should be treated as a measurable system property rather than an assumed outcome. Future educational systems should extend \textit{Informational Constraints \& Constrained Direct Manipulation} (R4a) to render clickable source citations and low-confidence highlights, and pair them with \textit{Structural Authorship} (A1b) review-and-edit actions. Recent work such as \textit{VeriGrader}~\cite{lin2026verigrader} offers an early step in this direction by visually linking LLM grading outputs to reference scoring points. Together, these steps would align system design and evaluation more closely with the requirements of trustworthy, scalable educational use.

\end{newframed}}{\begin{framed}
\noindent
\textbf{\large Future Agenda 2: Designing for Privacy and Reliability in GenAI-Based Education}

Drawing on the observed privacy reporting and reliability gaps, future work should move beyond capability-driven prototypes toward educational systems that make data handling and reliability explicit design concerns (e.g., clearly specifying what data are collected). In parallel, reliability should be treated as a measurable system property rather than an assumed outcome. Future educational systems should extend \textit{Informational Constraints \& Constrained Direct Manipulation} (R4a) to render clickable source citations and low-confidence highlights, and pair them with \textit{Structural Authorship} (A1b) review-and-edit actions. Recent work such as \textit{VeriGrader}~\cite{lin2026verigrader} offers an early step in this direction by visually linking LLM grading outputs to reference scoring points. Together, these steps would align system design and evaluation more closely with the requirements of trustworthy, scalable educational use.

\end{framed}}

\subsection{The Beginner Bias and the Reasoning Ceiling}
\label{sec:disc_beginner}
Combining our review with prior syntheses in intelligent tutoring research, we identify a structural bias that remains under-addressed in interactive GenAI learning systems: designs and evaluations overwhelmingly focus on novices, with limited attention to advanced learners. In our corpus, only 9 papers (8.1\%) explicitly targeted or evaluated designs for advanced proficiency levels. Correspondingly, design and evaluation attention is concentrated on basic procedural tasks, with limited attention to advanced objectives, including deep conceptual understanding, conceptual change, and complex model building~\cite{conati2009intelligent}.

\noindent
\textbf{The Complexity Gap.} A primary driver of this bias is task structure. Reviewed systems cluster in tasks with clear rules and easily checked steps, such as introductory coding and basic arithmetic. In contrast, complex, open-ended learning activities receive less design and evaluation attention~\cite{conati2009intelligent}. In such settings, correctness is often nuanced and context-dependent, and the system must interpret partial progress, implicit assumptions, and cross-representational reasoning. This distribution leaves limited evidence about how GenAI scaffolding addresses the deep structural relationships required for expert-level mastery~\cite{liu2025eliciting}.

\noindent
\textbf{The Verification Gap in Multi-Step Reasoning.} The reviewed corpus gives limited attention to verification across multi-step reasoning. Even when systems use RAG to anchor responses, the reviewed evaluations rarely examine logical consistency across long inference chains. Retrieved concepts may be factually correct while a derivation contains subtle logical fallacies or calculation errors. For advanced learners constructing a mental model of a complex phenomenon, such errors may contribute to misconceptions~\cite{kulgemeyer2023misconceptions}.

\noindent
\textbf{The Expertise Reversal Effect.} Furthermore, evaluating advanced learners with systems designed for novices risks a pedagogical misalignment known as the \textbf{expertise reversal effect}~\citep{articlesweller}. Advanced learning typically occurs after foundational schemas are established. If a GenAI system defaults to a novice mode, providing heavy scaffolding, granular hints, and redundant explanations, it can impose extraneous cognitive load on expert learners. Instead of facilitating learning, the system can become a hindrance, reducing efficiency and inhibiting the transfer of knowledge.

\aptLtoX{\begin{newframed}
\noindent
\textbf{\large Future Agenda 3: Bridging the Expertise Gap}

To address these limitations, future systems should use interaction mechanisms that surface uncertainty and support verification. For example, they could combine \textit{Learner--LLM Co-Decomposition} (R2a) with \textit{Informational Constraints \& Constrained Direct Manipulation} (R4a). Because such systems will still make reasoning errors, research should test how these errors affect advanced learners: whether they reinforce misconceptions, or, framed as \textit{Teachable Agents} (A1a), let students learn by critiquing the AI. Finally, to avoid the expertise reversal effect, interfaces should fade scaffolding: once learners demonstrate expertise, the gates of a \textit{Planning-First Workflow} (R1a) and \textit{Deliberate Friction} (R1b) can become optional, replaced by on-demand counter-arguments that challenge learners rather than repeat what they know.

\end{newframed}}{\begin{framed}
\noindent
\textbf{\large Future Agenda 3: Bridging the Expertise Gap}

To address these limitations, future systems should use interaction mechanisms that surface uncertainty and support verification. For example, they could combine \textit{Learner--LLM Co-Decomposition} (R2a) with \textit{Informational Constraints \& Constrained Direct Manipulation} (R4a). Because such systems will still make reasoning errors, research should test how these errors affect advanced learners: whether they reinforce misconceptions, or, framed as \textit{Teachable Agents} (A1a), let students learn by critiquing the AI. Finally, to avoid the expertise reversal effect, interfaces should fade scaffolding: once learners demonstrate expertise, the gates of a \textit{Planning-First Workflow} (R1a) and \textit{Deliberate Friction} (R1b) can become optional, replaced by on-demand counter-arguments that challenge learners rather than repeat what they know.

\end{framed}}

\subsection{From Surface Decoration to Deep Pedagogical Steering}
\label{sec:disc_personalization}

Personalization is frequently presented as a core advantage of GenAI in education: Many reviewed papers explicitly referenced or implemented some form of personalized learning. However, a closer examination of these systems reveals a substantial gap between stated goals and implemented mechanisms. Across the literature, we identify three recurring limitations that constrain the pedagogical depth of personalization.

\noindent
\textbf{Surface Personalization Without Instructional Change.}
Two broad approaches to personalization appear in the literature. One adapts content by inserting learner-specific information, such as interests or examples, into fixed task templates, prompts, or generative references. The other aims to infer learner profiles and generate different instructional materials accordingly. In the first and more common approach, personalization primarily operates at the level of contextual framing. While substituting examples (e.g., changing the theme of a math problem from apples to video games) can increase relevance, it rarely alters instructional strategy or targets underlying misconceptions. As a result, personalization improves engagement without substantially changing how learning support is provided.

\noindent
\textbf{Limited Support for Longitudinal Modeling.}
Meaningful differentiation depends on understanding how learners change over time. Yet, papers in our review rarely report learner state persisting across sessions, so each interaction is a cold start. Even systems designed for long-term interaction, such as \textit{CodeAid}~\cite{CodeAidKazemitabaarYWH24} and \textit{DBox}~\cite{DBoxMaWZMW25}, primarily reason over the immediate task context rather than maintaining a learner model that captures recurring errors, progress, or strategy use. Without longitudinal representations, systems can adapt individual tasks but cannot support coherent learning trajectories that build on prior performance.

\noindent
\textbf{Rule-Based Control of Learning Paths.}
Despite frequent references to AI-driven learning paths, most reviewed papers describe predefined, rule-based sequencing, with GenAI used primarily to generate content within fixed branches. Only 4 papers (3.6\%) described architectures in which generative models influenced curriculum or practice-path structure itself. Few systems currently combine generative AI with established adaptive pedagogies such as mastery learning, where the pace of progress depends on the demonstrated level of understanding rather than time or a fixed sequence~\cite{guskey2005formative}. In such settings, formative assessment and targeted feedback guide learners toward more challenging material, providing a principled basis for adaptive path planning.

\aptLtoX{\begin{newframed}
\noindent
\textbf{\large Future Agenda 4: From Personalization to Adaptive Pedagogical Steering}

Rather than treating learners as static types or personalizing content through superficial contextual cues, future work should focus on \textit{deep pedagogical steering}: using ongoing formative assessment to select instructional strategies, adjust task difficulty, and offer negotiable next-step branch selectors (\textit{Co-Creation through Iterative Decision-Making}, A2a) as learners’ understanding evolves. This shift aligns generative capabilities with adaptive instruction and supports learning over time.

\end{newframed}}{\begin{framed}
\noindent
\textbf{\large Future Agenda 4: From Personalization to Adaptive Pedagogical Steering}

Rather than treating learners as static types or personalizing content through superficial contextual cues, future work should focus on \textit{deep pedagogical steering}: using ongoing formative assessment to select instructional strategies, adjust task difficulty, and offer negotiable next-step branch selectors (\textit{Co-Creation through Iterative Decision-Making}, A2a) as learners’ understanding evolves. This shift aligns generative capabilities with adaptive instruction and supports learning over time.

\end{framed}}

\subsection{From Atomic Tools to Synergistic Ecosystems}
\label{sec:disc_ecosystem}

Our review of systems that address both learner and educator roles reveals a persistent fragmentation in current designs. Among the 111 papers, only 25 (22.5\%) explicitly support both groups. Even in these cases, learner-facing and educator-facing functionalities are typically implemented as separate components rather than as an integrated system.

\noindent
\textbf{The Configuration–Consumption Disconnect.}
A typical pattern is that educators participate only before or after learner interaction. In systems such as \textit{HistoChat}~\cite{HistoChatKhatiwadaCNGM25} and \textit{Ruffle\&Riley}~\cite{RuffleSchmuckerXAM24}, educators configure prompts or parameters in advance but are not involved once learners begin interacting with the AI. In others, including \textit{CodeAid}~\cite{CodeAidKazemitabaarYWH24} and \textit{UbiLearn}~\cite{UbiLearnArakawaNY25}, information flows from learners to educators only after the fact, usually through aggregated dashboards. This separation can limit educators’ ability to respond to emerging difficulties and reduce their role to retrospective assessment rather than ongoing instructional support.

\noindent
\textbf{Limited Support for Real-Time Coordination.}
Across the 25 dual-role papers, only five reported a real-time human–AI–human loop~\cite{BrickSmartLiuZZWZXNZX25, CharacterCritiqueWangPJZC0LHZSQ25, ClassMetaLiuZZJHPR24, EMoolyLyuLATZKZ24, PiecingDohertyPBZDBPH25}. In these systems, student interaction data trigger immediate signals to educators, whose interventions can directly influence how the AI scaffolds subsequent activity. Such designs enable timely instructional adjustment but remain the exception rather than the norm.

\noindent
\textbf{Design Examples of Integrated Roles.}
Systems such as \textit{BrickSmart}~\cite{BrickSmartLiuZZWZXNZX25}, \textit{ClassMeta}~\cite{ClassMetaLiuZZJHPR24}, and \textit{Jigsaw Agent}~\cite{PiecingDohertyPBZDBPH25} illustrate the benefits of tighter integration. By sharing interaction spaces or real-time views between learners, educators, and AI agents, these systems keep educators actively involved during learning activities, allowing them to complement AI-generated support with human judgment.

\aptLtoX{\begin{newframed}
\noindent
\textbf{\large Future Agenda 5: Toward Coordinated Multi-Stakeholder Systems}

We argue that real-time interaction loops and longitudinal learner models should be designed together rather than in isolation: (1) \textbf{From interaction to model.} Interaction logs structured in real time (\textit{Structuring Videos and Interaction Logs}, R2b) and educator interventions can provide fine-grained signals to update persistent learner models. (2) \textbf{From model to interaction.} Persistent learner models can inform when and how educators intervene during live activities, drawing in parents, peers, and teachers (\textit{Mobilizing the Learning Ecosystem}, B2c).
Designing for this bidirectional coupling moves educators beyond post-hoc oversight toward active orchestration across time and participants.

\end{newframed}}{\begin{framed}
\noindent
\textbf{\large Future Agenda 5: Toward Coordinated Multi-Stakeholder Systems}

We argue that real-time interaction loops and longitudinal learner models should be designed together rather than in isolation: (1) \textbf{From interaction to model.} Interaction logs structured in real time (\textit{Structuring Videos and Interaction Logs}, R2b) and educator interventions can provide fine-grained signals to update persistent learner models. (2) \textbf{From model to interaction.} Persistent learner models can inform when and how educators intervene during live activities, drawing in parents, peers, and teachers (\textit{Mobilizing the Learning Ecosystem}, B2c).
Designing for this bidirectional coupling moves educators beyond post-hoc oversight toward active orchestration across time and participants.

\end{framed}}

\subsection{Disciplinary Disparities and Structural Gaps}
\label{sec:disc_disciplinary}

\begin{figure*}[t]
    \centering
    \includegraphics[width=\textwidth]{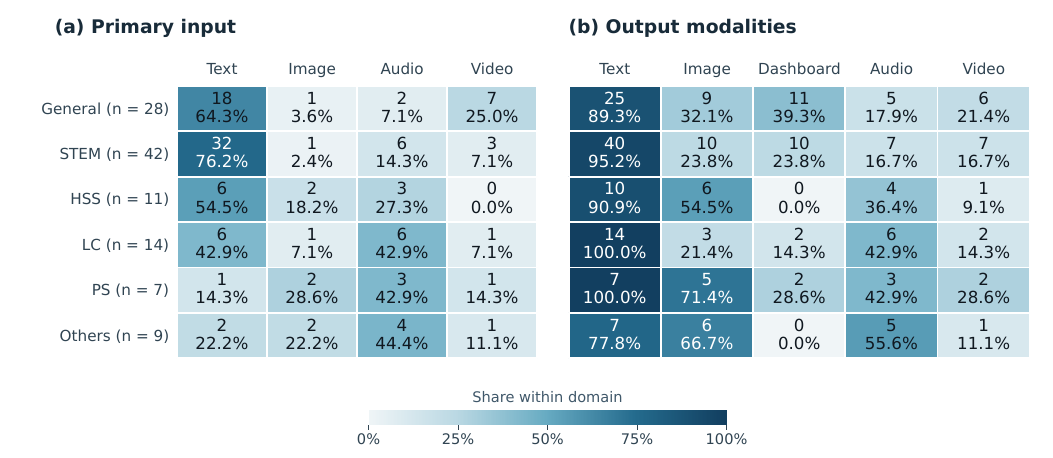}
    \caption{Distribution of input and output modalities across disciplinary domains (n = 111, normalized by per-domain totals). (a) Primary input modalities and (b) multi-label output modalities by domain (General, STEM, HSS, LC, PS, Others). Cell values indicate counts and per-domain percentages; darker shading denotes higher per-domain percentage.}
    \Description{Dual heatmaps normalized by per-domain totals across 111 papers. In panel (a), text leads inputs in STEM (32/42, 76.2\%), General (18/28, 64.3\%), and HSS (6/11, 54.5\%), ties with audio in LC (6/14, 42.9\% each), while audio leads PS (3/7, 42.9\%) and Others (4/9, 44.4\%). In panel (b), text is the most common output in every domain (77.8\% to 100.0\%).}
    \label{fig:modality_heatmap}
\end{figure*}

\begin{figure*}[t]
    \centering
    \includegraphics[width=\textwidth]{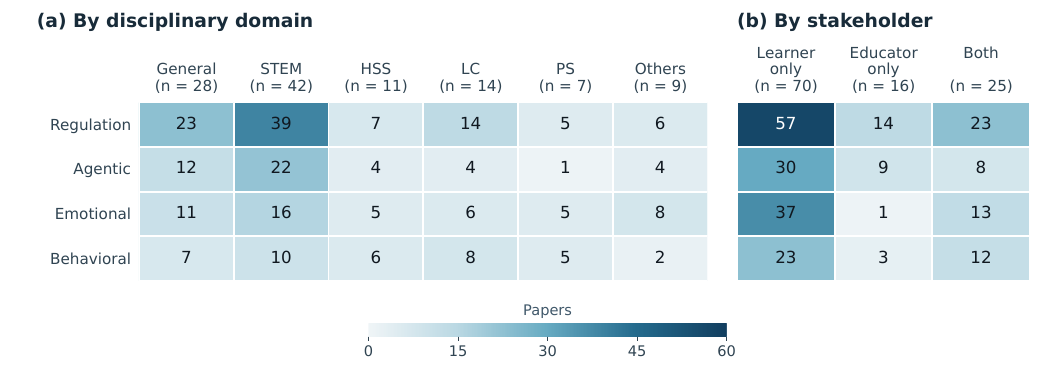}
    \caption{Interaction need dimensions by domain and stakeholder focus (n = 111, multi-label coding). (a) Counts of the four interaction needs (Regulation, Agentic, Emotional, and Behavioral) across disciplinary domains (General, STEM, HSS, LC, PS, Others). (b) Counts of the same needs across stakeholder targets (Learner only, Educator only, Both). Numbers denote frequencies; darker shading indicates higher counts.}
    \Description{In the domain panel across 111 papers, regulation in STEM is the highest cell, with a count of 39. In the stakeholder panel, learner-only has the highest count in all four rows, peaking at 57 for regulation.}
    \label{fig:engagement_heatmap}
\end{figure*}

We analyze how disciplines correspond to input--output modalities and to specific interaction needs.

\noindent
\textbf{The Multimodal Gap.}
As shown in Figure~\ref{fig:modality_heatmap}, there is a striking imbalance in interaction modalities. Normalized by domain, text leads primary input in STEM, General, and HSS, ties with audio in LC, and trails audio in PS and Others, while text leads output in every domain. In contrast, multimodal capabilities remain sparsely represented in several disciplinary contexts, particularly image and video input in STEM and HSS. The limited use of non-text input in these domains suggests a missed opportunity to support dual coding and accessible learning for younger children or those with reading difficulties.

\noindent
\textbf{Educator Emotional Neglect.}
A closer inspection of Figure~\ref{fig:engagement_heatmap} reveals that among educator-only tools (16 papers), Emotional needs are nearly absent. The single exception~\cite{CoVargasYSM24} focuses on helping special education teachers create emotionally supportive content for students with complex communication needs—not on addressing the emotional labor or wellbeing of educators themselves. We interpret this as a notable gap, given that teacher burnout and emotional exhaustion are documented barriers to effective instruction~\cite{klusmann2022exhaustion}.

\noindent
\textbf{Language Learning Beyond the Classroom.}
In the LC domain, image and video inputs remain scarce. The few exceptions~\cite{PromptLindrupJWBRN25,TaskChopadePLK23} integrate these modalities into structured classroom settings—supporting writing instruction or workplace English training. No reviewed papers report systems that leverage daily-life images or videos as learning material, despite language acquisition being naturally embedded in everyday contexts.

\noindent
\textbf{Unexplored Modality-Domain Combinations.}
Beyond the general text-centricity, several specific modality-domain combinations remain rare:
\begin{itemize}
    \item \textit{STEM with Image Input}: While STEM education typically relies on abstract symbolic representations, image-based inputs remain rare (only 1 of 42 STEM papers~\cite{InteractivePielageSMR25}), despite the potential of visual analogies and interactive image editing for introducing complex concepts.
    \item \textit{HSS with Video Input}: Using video as an input modality—for example, analyzing film clips to teach literary or historical concepts—remains unexplored in the Humanities and Social Sciences.
    \item \textit{HSS with Visualization Output}: Humanities disciplines could benefit from dynamic visualizations (e.g., timelines, concept maps) that make abstract relationships more tangible.
\end{itemize}

\subsection{Limitations}
\label{sec:limitations}
Three scoping decisions bound how our conclusions generalize.

\noindent
\textbf{Venue and publication scope.} We restricted the corpus to premier HCI and learning-technology proceedings, excluding education journals (e.g., \textit{Computers \& Education}, \textit{IJAIED}, \textit{BJET}); two searched venues (ACM L@S, LAK) yielded no eligible systems. This biases the corpus toward artifact-oriented work, so our corpus-level claims characterize the design space and do not provide comparative estimates of learning effectiveness.

\noindent
\textbf{Search window and query design.} The review covers 2022--2025 work, with initial screening completed in December 2025. We omitted the broad token ``learning'' to control noise, compensating with venue-scoped retrieval and manual omission checks; systems outside these venues or terms may still be missed.

\noindent
\textbf{Coding, language, and temporal bounds.} Category assignments involve interpretive judgment, and we considered only English-language work, which may under-represent systems reported in other languages. As the field evolves rapidly, our conclusions are tied to the 2022--2025 model generation and should be revisited as capabilities shift.

\section{Conclusion}

We reviewed 111 evaluated interactive GenAI systems from HCI and learning-technology venues to examine how interfaces address educational needs beyond standard chat. Across these studies, we argue that how an interface structures interaction matters as much as what the model generates. Default chat returns complete answers on the first turn, letting learners skip planning and verification and leaving educators little control over instructional structure.

Grounded in engagement and self-regulated learning theories~\cite{fredricks2004school, zimmerman2002becoming, reeve2011agency}, we map four theory-derived interaction needs (\textit{Regulation}, \textit{Agentic}, \textit{Emotional}, and \textit{Behavioral}) onto 21 coded UI mechanisms ($\kappa = 0.88$). Rather than relying on one-shot prompting, reviewed systems use concrete interface actions: gating answers behind planning steps (R1a), letting learners edit subgoal trees (R2a), bounding outputs with citations or structured widgets (R4a), and providing private rehearsal spaces (E1a).

The corpus also highlights five gaps for future work: 82 of 111 papers lack evaluations of at least one week or a delayed retest, 104 rely on proprietary APIs with limited privacy or grounding reporting, only 9 target advanced learners, only 4 let generative models shape learning paths, and only 5 of 25 dual-role papers report real-time loops. Addressing these gaps requires concrete interface and evaluation practices: logging voluntary use and scaffold skips over weeks, surfacing citations and review controls, fading novice gates as expertise grows, steering paths through formative assessment, and connecting live educator views to persistent learner models.

\begin{acks}
This project is supported by the Ministry of Education, Singapore, under its Academic Research Fund Tier 1 (NTU Tier 1, RG104/25), and by the NTU Start Up Grant awarded to Yong Wang. Any opinions, findings and conclusions or recommendations expressed in this material are those of the author(s) and do not reflect the views of the Ministry of Education, Singapore.
\end{acks}

\section*{GenAI Usage Disclosure}
The authors used generative AI tools (ChatGPT and Claude) to polish the language of the manuscript and to assist with formatting and typesetting, including the LaTeX layout and the arrangement of tables and figures. The authors reviewed and edited all AI-assisted output and take full responsibility for the content of this paper.

\bibliographystyle{ACM-Reference-Format}
\bibliography{reference}

\appendix
\definecolor{cUser}{HTML}{4E79A7} %
\definecolor{cNeeds}{HTML}{59A14F} %
\definecolor{cMod}{HTML}{F28E2B}   %

\definecolor{cSTEM}{HTML}{4E79A7}
\definecolor{cART}{HTML}{F28E2B}
\definecolor{cLang}{HTML}{E15759}
\definecolor{cOtherDom}{HTML}{76B7B2}

\newcommand{\sq}[1]{\textcolor{#1}{\rule{1.2ex}{1.2ex}}}
\newcommand{\sqgray}{\textcolor{lightgray!30}{\rule{1.2ex}{1.2ex}}}

\section{Appendix}

\subsection{Legend}
\begin{itemize}
    \item \textbf{Domain}: STEM, Humanities \& Social Science (HSS), Language \& Communication (LC), Practical Skills (PS), General, Others
    \item \textbf{Target User}: \sq{cUser} (Learner / Educator)
    \item \textbf{Interaction Needs}: \sq{cNeeds} (Regulation / Agentic / Emotional / Behavioral)
    \item \textbf{Primary Input}: T (Text), I (Image), A (Audio), V (Video)
    \item \textbf{Output Modality}: \sq{cMod} (T: Text / I: Image / D: Visualization Dashboard / A: Audio / V: Video)
\end{itemize}

\begin{table*}[h!]
\caption{Analysis of GenAI Educational Papers (1 of 3)}
\label{tab:paper_analysis_appendix}
\Description{Part 1 of a three-part table listing 111 studies. Each row records a reference, publication venue and year, domain, target users, needs, primary input, and output modalities. Filled squares indicate the categories that apply to a study.}
\centering
\normalsize
\setlength{\tabcolsep}{4pt}
\renewcommand{\arraystretch}{1.13}
\begin{tabular*}{\textwidth}{@{\extracolsep{\fill}}l
  ccc !{\hspace{3pt}} cc !{\hspace{3pt}} cccc
  !{\hspace{3pt}} c !{\hspace{3pt}} ccccc@{}}
\toprule
& & & & \multicolumn{2}{c}{\textbf{Users}} & \multicolumn{4}{c}{\textbf{Needs}} & \textbf{Input} & \multicolumn{5}{c}{\textbf{Output Modality}} \\
\cmidrule(lr){5-6} \cmidrule(lr){7-10} \cmidrule(lr){12-16}
\textbf{Reference} & \textbf{Venue} & \textbf{Year} & \textbf{Domain} & \textbf{L} & \textbf{E} & \textbf{R} & \textbf{A} & \textbf{E} & \textbf{B} & \textbf{Main} & \textbf{T} & \textbf{I} & \textbf{D} & \textbf{A} & \textbf{V} \\
\midrule
Zhu et al. \cite{ExploringZhuYT025} & CHI & 2025 & HSS & \sq{cUser} & \sqgray & \sq{cNeeds} & \sqgray & \sq{cNeeds} & \sq{cNeeds}  & \textbf{A} & \sq{cMod} & \sqgray & \sqgray & \sq{cMod} & \sqgray \\
Zhu et al. \cite{AutoPBLZhuYYTYS25} & CHI & 2025 & STEM & \sq{cUser} & \sqgray & \sq{cNeeds} & \sqgray & \sqgray & \sqgray  & \textbf{T} & \sq{cMod} & \sqgray & \sqgray & \sqgray & \sqgray \\
Zhao et al. \cite{UnlockingZhaoPCZDWHW25} & CHI & 2025 & LC & \sq{cUser} & \sqgray & \sq{cNeeds} & \sqgray & \sq{cNeeds} & \sq{cNeeds}  & \textbf{A} & \sq{cMod} & \sqgray & \sqgray & \sq{cMod} & \sq{cMod} \\
Zhao et al. \cite{NoteItZhaoJZCCDJQQN25} & UIST & 2025 & General & \sq{cUser} & \sqgray & \sq{cNeeds} & \sq{cNeeds} & \sqgray & \sqgray  & \textbf{V} & \sq{cMod} & \sq{cMod} & \sq{cMod} & \sqgray & \sq{cMod} \\
Zhang et al. \cite{BreakingZhangSA25} & CHI & 2025 & HSS & \sq{cUser} & \sqgray & \sq{cNeeds} & \sq{cNeeds} & \sqgray & \sqgray  & \textbf{T} & \sq{cMod} & \sqgray & \sqgray & \sqgray & \sqgray \\
Yuan et al. \cite{OLiMentYuanFLK25} & AIED & 2025 & STEM & \sq{cUser} & \sqgray & \sq{cNeeds} & \sq{cNeeds} & \sqgray & \sqgray  & \textbf{T} & \sq{cMod} & \sqgray & \sqgray & \sqgray & \sqgray \\
Yan et al. \cite{SocialYanX25} & CSCW & 2025 & Others & \sq{cUser} & \sqgray & \sq{cNeeds} & \sq{cNeeds} & \sq{cNeeds} & \sqgray  & \textbf{T} & \sq{cMod} & \sq{cMod} & \sqgray & \sqgray & \sqgray \\
Wang et al. \cite{GenerativeWangWLBC25} & CSCW & 2025 & STEM & \sq{cUser} & \sqgray & \sq{cNeeds} & \sqgray & \sq{cNeeds} & \sqgray  & \textbf{A} & \sq{cMod} & \sqgray & \sqgray & \sq{cMod} & \sq{cMod} \\
Wang et al. \cite{ExploringWangFWCLP25} & CSCW & 2025 & HSS & \sq{cUser} & \sq{cUser} & \sq{cNeeds} & \sqgray & \sq{cNeeds} & \sq{cNeeds}  & \textbf{A} & \sq{cMod} & \sq{cMod} & \sqgray & \sqgray & \sqgray \\
Wang et al. \cite{CharacterCritiqueWangPJZC0LHZSQ25} & CHI & 2025 & Others & \sq{cUser} & \sq{cUser} & \sq{cNeeds} & \sq{cNeeds} & \sqgray & \sqgray  & \textbf{A} & \sq{cMod} & \sq{cMod} & \sqgray & \sq{cMod} & \sqgray \\
Tumedei et al. \cite{FromTumedeiCNP25} & DIS & 2025 & STEM & \sq{cUser} & \sqgray & \sq{cNeeds} & \sq{cNeeds} & \sq{cNeeds} & \sqgray  & \textbf{A} & \sq{cMod} & \sq{cMod} & \sq{cMod} & \sq{cMod} & \sqgray \\
Torre et al. \cite{JELAITorreVSO25} & AIED & 2025 & STEM & \sq{cUser} & \sq{cUser} & \sq{cNeeds} & \sqgray & \sqgray & \sqgray  & \textbf{T} & \sq{cMod} & \sqgray & \sqgray & \sqgray & \sqgray \\
Tang et al. \cite{BreakingTangSN0SL25} & CSCW & 2025 & Others & \sq{cUser} & \sqgray & \sq{cNeeds} & \sq{cNeeds} & \sq{cNeeds} & \sqgray  & \textbf{T} & \sq{cMod} & \sqgray & \sqgray & \sqgray & \sqgray \\
Tan et al. \cite{ExploringTanATSW25} & CHI & 2025 & General & \sq{cUser} & \sqgray & \sqgray & \sqgray & \sq{cNeeds} & \sqgray  & \textbf{T} & \sq{cMod} & \sq{cMod} & \sqgray & \sq{cMod} & \sq{cMod} \\
Steenstra et al. \cite{ScaffoldingSteenstraNB25} & CHI & 2025 & PS & \sq{cUser} & \sqgray & \sqgray & \sqgray & \sq{cNeeds} & \sq{cNeeds}  & \textbf{T} & \sq{cMod} & \sqgray & \sq{cMod} & \sqgray & \sqgray \\
Stamatakis et al. \cite{EnhancingStamatakisBWEH25} & AIED & 2025 & General & \sq{cUser} & \sqgray & \sqgray & \sq{cNeeds} & \sqgray & \sqgray  & \textbf{T} & \sq{cMod} & \sqgray & \sqgray & \sqgray & \sq{cMod} \\ %
Shu et al. \cite{FretMateShuSCOCS25} & IUI & 2025 & PS & \sq{cUser} & \sqgray & \sq{cNeeds} & \sqgray & \sq{cNeeds} & \sq{cNeeds}  & \textbf{A} & \sq{cMod} & \sq{cMod} & \sq{cMod} & \sqgray & \sqgray \\
Shen et al. \cite{eaSELShenCFS25} & CHI & 2025 & Others & \sq{cUser} & \sq{cUser} & \sq{cNeeds} & \sqgray & \sq{cNeeds} & \sqgray  & \textbf{V} & \sq{cMod} & \sqgray & \sqgray & \sq{cMod} & \sq{cMod} \\
Shao et al. \cite{UnlockingShaoYGHY025} & CHI & 2025 & STEM & \sq{cUser} & \sq{cUser} & \sq{cNeeds} & \sq{cNeeds} & \sqgray & \sqgray  & \textbf{T} & \sq{cMod} & \sqgray & \sqgray & \sqgray & \sqgray \\
Rodrigo et al. \cite{InitialRodrigoCACDSV25} & AIED & 2025 & STEM & \sq{cUser} & \sqgray & \sq{cNeeds} & \sqgray & \sqgray & \sqgray  & \textbf{A} & \sq{cMod} & \sq{cMod} & \sqgray & \sq{cMod} & \sq{cMod} \\
Reza et al. \cite{PromptHiveRezaABP25} & CHI & 2025 & STEM & \sqgray & \sq{cUser} & \sq{cNeeds} & \sq{cNeeds} & \sqgray & \sqgray  & \textbf{T} & \sq{cMod} & \sqgray & \sqgray & \sqgray & \sqgray \\
Pielage et al. \cite{InteractivePielageSMR25} & IUI & 2025 & STEM & \sqgray & \sq{cUser} & \sq{cNeeds} & \sqgray & \sqgray & \sq{cNeeds}  & \textbf{I} & \sqgray & \sq{cMod} & \sqgray & \sqgray & \sq{cMod} \\
Phung et al. \cite{PlanPhungCWSB25} & AIED & 2025 & STEM & \sq{cUser} & \sqgray & \sq{cNeeds} & \sqgray & \sqgray & \sq{cNeeds}  & \textbf{T} & \sq{cMod} & \sqgray & \sqgray & \sqgray & \sqgray \\
Peng et al. \cite{GLITTERPengYZL25} & UIST & 2025 & STEM & \sq{cUser} & \sqgray & \sq{cNeeds} & \sq{cNeeds} & \sq{cNeeds} & \sqgray  & \textbf{T} & \sq{cMod} & \sqgray & \sq{cMod} & \sqgray & \sqgray \\
Pan et al. \cite{TutorUpPanSBLAZTX25} & CHI & 2025 & STEM & \sqgray & \sq{cUser} & \sq{cNeeds} & \sqgray & \sqgray & \sq{cNeeds}  & \textbf{T} & \sq{cMod} & \sqgray & \sqgray & \sqgray & \sqgray \\
Pan et al. \cite{ELLMAPanKWP25} & DIS & 2025 & LC & \sq{cUser} & \sqgray & \sq{cNeeds} & \sqgray & \sq{cNeeds} & \sq{cNeeds}  & \textbf{A} & \sq{cMod} & \sqgray & \sqgray & \sq{cMod} & \sq{cMod} \\
Pan et al. \cite{AMQuestionerPanZWLQYP25} & CSCW & 2025 & LC & \sq{cUser} & \sqgray & \sq{cNeeds} & \sqgray & \sqgray & \sqgray  & \textbf{T} & \sq{cMod} & \sqgray & \sq{cMod} & \sqgray & \sqgray \\
Norberg et al. \cite{UsingNorbergMLMAR25} & AIED & 2025 & STEM & \sq{cUser} & \sqgray & \sqgray & \sqgray & \sq{cNeeds} & \sqgray  & \textbf{T} & \sq{cMod} & \sqgray & \sqgray & \sqgray & \sqgray \\
Mittal et al. \cite{AskademiaMittalTBRN25} & AIED & 2025 & STEM & \sq{cUser} & \sqgray & \sq{cNeeds} & \sqgray & \sqgray & \sqgray  & \textbf{T} & \sq{cMod} & \sqgray & \sqgray & \sqgray & \sq{cMod} \\
Maiti and Goel \cite{CanMaitiG25} & IUI & 2025 & General & \sq{cUser} & \sqgray & \sq{cNeeds} & \sq{cNeeds} & \sqgray & \sqgray  & \textbf{T} & \sq{cMod} & \sqgray & \sqgray & \sqgray & \sqgray \\
Ma et al. \cite{DBoxMaWZMW25} & CHI & 2025 & STEM & \sq{cUser} & \sqgray & \sq{cNeeds} & \sq{cNeeds} & \sqgray & \sqgray  & \textbf{T} & \sq{cMod} & \sqgray & \sq{cMod} & \sqgray & \sqgray \\
Liu et al. \cite{UnderstandingLiuHSKW25} & AIED & 2025 & STEM & \sq{cUser} & \sq{cUser} & \sq{cNeeds} & \sq{cNeeds} & \sqgray & \sqgray  & \textbf{T} & \sq{cMod} & \sqgray & \sqgray & \sqgray & \sqgray \\
Liu et al. \cite{SandTouchLiuRFLHW0025} & CHI & 2025 & HSS & \sq{cUser} & \sqgray & \sqgray & \sqgray & \sq{cNeeds} & \sq{cNeeds}  & \textbf{I} & \sq{cMod} & \sq{cMod} & \sqgray & \sq{cMod} & \sqgray \\
Liu et al. \cite{BrickSmartLiuZZWZXNZX25} & CHI & 2025 & STEM & \sq{cUser} & \sq{cUser} & \sq{cNeeds} & \sqgray & \sq{cNeeds} & \sq{cNeeds}  & \textbf{V} & \sq{cMod} & \sq{cMod} & \sq{cMod} & \sqgray & \sq{cMod} \\
Lindrup et al. \cite{PromptLindrupJWBRN25} & DIS & 2025 & LC & \sq{cUser} & \sq{cUser} & \sq{cNeeds} & \sq{cNeeds} & \sqgray & \sq{cNeeds}  & \textbf{I} & \sq{cMod} & \sq{cMod} & \sqgray & \sqgray & \sqgray \\
Lee et al. \cite{SoLeeLZZLB25} & AIED & 2025 & STEM & \sqgray & \sq{cUser} & \sqgray & \sq{cNeeds} & \sqgray & \sqgray  & \textbf{T} & \sq{cMod} & \sqgray & \sq{cMod} & \sqgray & \sqgray \\
Kim et al. \cite{HistoChatKhatiwadaCNGM25} & CSCW & 2025 & HSS & \sq{cUser} & \sq{cUser} & \sq{cNeeds} & \sqgray & \sq{cNeeds} & \sqgray  & \textbf{T} & \sq{cMod} & \sqgray & \sqgray & \sqgray & \sqgray \\
Kazemitabaar et al. \cite{ExploringKazemitabaarHSHG25} & IUI & 2025 & STEM & \sq{cUser} & \sqgray & \sq{cNeeds} & \sq{cNeeds} & \sqgray & \sqgray  & \textbf{T} & \sq{cMod} & \sqgray & \sqgray & \sqgray & \sqgray \\
\bottomrule
\end{tabular*}
\end{table*}

\begin{table*}[h!]
\caption{Analysis of GenAI Educational Papers (2 of 3)}
\Description{Part 2 of a three-part table listing 111 studies. Each row records a reference, publication venue and year, domain, target users, needs, primary input, and output modalities. Filled squares indicate the categories that apply to a study.}
\centering
\normalsize
\setlength{\tabcolsep}{4pt}
\renewcommand{\arraystretch}{1.13}
\begin{tabular*}{\textwidth}{@{\extracolsep{\fill}}l
  ccc !{\hspace{3pt}} cc !{\hspace{3pt}} cccc
  !{\hspace{3pt}} c !{\hspace{3pt}} ccccc@{}}
\toprule
& & & & \multicolumn{2}{c}{\textbf{Users}} & \multicolumn{4}{c}{\textbf{Needs}} & \textbf{Input} & \multicolumn{5}{c}{\textbf{Output Modality}} \\
\cmidrule(lr){5-6} \cmidrule(lr){7-10} \cmidrule(lr){12-16}
\textbf{Reference} & \textbf{Venue} & \textbf{Year} & \textbf{Domain} & \textbf{L} & \textbf{E} & \textbf{R} & \textbf{A} & \textbf{E} & \textbf{B} & \textbf{Main} & \textbf{T} & \textbf{I} & \textbf{D} & \textbf{A} & \textbf{V} \\
\midrule
Karumbaiah et al. \cite{AIBATKarumbaiahYB25} & AIED & 2025 & General & \sqgray & \sq{cUser} & \sq{cNeeds} & \sq{cNeeds} & \sqgray & \sqgray  & \textbf{T} & \sq{cMod} & \sqgray & \sq{cMod} & \sqgray & \sqgray \\
Kang et al. \cite{TutorCraftEaseKangZPZLWHTD25} & CHI & 2025 & STEM & \sqgray & \sq{cUser} & \sq{cNeeds} & \sq{cNeeds} & \sqgray & \sqgray  & \textbf{T} & \sq{cMod} & \sqgray & \sqgray & \sqgray & \sqgray \\
Joers et al. \cite{LLMJorsL25} & AIED & 2025 & LC & \sq{cUser} & \sqgray & \sq{cNeeds} & \sq{cNeeds} & \sq{cNeeds} & \sqgray  & \textbf{T} & \sq{cMod} & \sqgray & \sqgray & \sqgray & \sqgray \\
Jin et al. \cite{LearningJinLHSZ25} & AIED & 2025 & HSS & \sq{cUser} & \sqgray & \sqgray & \sq{cNeeds} & \sqgray & \sqgray  & \textbf{T} & \sq{cMod} & \sqgray & \sqgray & \sq{cMod} & \sqgray \\
Jiang et al. \cite{DesigningJiangFXKFZ025} & CHI & 2025 & PS & \sq{cUser} & \sq{cUser} & \sq{cNeeds} & \sqgray & \sqgray & \sq{cNeeds}  & \textbf{V} & \sq{cMod} & \sq{cMod} & \sqgray & \sqgray & \sq{cMod} \\
Ji et al. \cite{ReshapingJiHE25} & DIS & 2025 & PS & \sq{cUser} & \sq{cUser} & \sq{cNeeds} & \sq{cNeeds} & \sqgray & \sq{cNeeds}  & \textbf{A} & \sq{cMod} & \sq{cMod} & \sqgray & \sq{cMod} & \sq{cMod} \\
Ji et al. \cite{ClassCometJiAZ25} & DIS & 2025 & General & \sq{cUser} & \sqgray & \sq{cNeeds} & \sqgray & \sq{cNeeds} & \sqgray  & \textbf{V} & \sq{cMod} & \sqgray & \sqgray & \sqgray & \sqgray \\
Hu et al. \cite{MasterpieceHuWZJZWGY25} & UbiComp & 2025 & HSS & \sq{cUser} & \sqgray & \sq{cNeeds} & \sqgray & \sqgray & \sq{cNeeds}  & \textbf{A} & \sq{cMod} & \sq{cMod} & \sqgray & \sqgray & \sqgray \\
Hou et al. \cite{AnHouFARCJZG25} & AIED & 2025 & STEM & \sq{cUser} & \sqgray & \sq{cNeeds} & \sqgray & \sq{cNeeds} & \sqgray  & \textbf{T} & \sq{cMod} & \sq{cMod} & \sqgray & \sqgray & \sqgray \\
Ho et al. \cite{SETHoKLM25} & CHI & 2025 & General & \sq{cUser} & \sqgray & \sq{cNeeds} & \sqgray & \sq{cNeeds} & \sq{cNeeds}  & \textbf{I} & \sq{cMod} & \sq{cMod} & \sqgray & \sq{cMod} & \sqgray \\
Helgert et al. \cite{PromptHelgertWS25} & CHI EA & 2025 & General & \sq{cUser} & \sqgray & \sqgray & \sq{cNeeds} & \sq{cNeeds} & \sqgray  & \textbf{V} & \sq{cMod} & \sqgray & \sqgray & \sqgray & \sqgray \\
He et al. \cite{SupportingHeGYCSM25} & AIED & 2025 & LC & \sq{cUser} & \sqgray & \sq{cNeeds} & \sqgray & \sq{cNeeds} & \sqgray  & \textbf{A} & \sq{cMod} & \sqgray & \sqgray & \sq{cMod} & \sqgray \\
Hayashi et al. \cite{CollaborativeHayashiSK25} & AIED & 2025 & General & \sq{cUser} & \sqgray & \sq{cNeeds} & \sq{cNeeds} & \sq{cNeeds} & \sqgray  & \textbf{T} & \sq{cMod} & \sq{cMod} & \sqgray & \sqgray & \sqgray \\
Gao et al. \cite{FineGaoLSLYLSZWC25} & VIS & 2025 & STEM & \sq{cUser} & \sq{cUser} & \sq{cNeeds} & \sq{cNeeds} & \sq{cNeeds} & \sqgray  & \textbf{T} & \sq{cMod} & \sqgray & \sq{cMod} & \sqgray & \sqgray \\
Fu et al. \cite{CrackingFuLYNL25} & DIS & 2025 & STEM & \sq{cUser} & \sqgray & \sq{cNeeds} & \sq{cNeeds} & \sqgray & \sq{cNeeds}  & \textbf{T} & \sq{cMod} & \sq{cMod} & \sqgray & \sqgray & \sqgray \\
Faraji et al. \cite{DesigningFarajiTMMK25} & AIED & 2025 & General & \sqgray & \sq{cUser} & \sq{cNeeds} & \sqgray & \sqgray & \sqgray  & \textbf{T} & \sq{cMod} & \sqgray & \sqgray & \sqgray & \sqgray \\
Fan et al. \cite{LitLinkerFanZY0GP25} & CHI & 2025 & HSS & \sqgray & \sq{cUser} & \sq{cNeeds} & \sqgray & \sqgray & \sqgray  & \textbf{T} & \sq{cMod} & \sqgray & \sqgray & \sqgray & \sqgray \\
Fan et al. \cite{FromFanCMLTYW25} & CHI & 2025 & HSS & \sq{cUser} & \sqgray & \sqgray & \sq{cNeeds} & \sq{cNeeds} & \sqgray  & \textbf{T} & \sq{cMod} & \sq{cMod} & \sqgray & \sqgray & \sqgray \\
Doherty et al. \cite{PiecingDohertyPBZDBPH25} & CHI & 2025 & STEM & \sq{cUser} & \sq{cUser} & \sq{cNeeds} & \sqgray & \sq{cNeeds} & \sqgray  & \textbf{V} & \sq{cMod} & \sqgray & \sqgray & \sqgray & \sqgray \\
Divjak et al. \cite{LearningDivjakSVBG25} & AIED & 2025 & General & \sqgray & \sq{cUser} & \sq{cNeeds} & \sqgray & \sqgray & \sqgray  & \textbf{T} & \sq{cMod} & \sqgray & \sq{cMod} & \sqgray & \sqgray \\
Ding et al. \cite{ConsideringDingSM25} & AIED & 2025 & STEM & \sq{cUser} & \sq{cUser} & \sq{cNeeds} & \sq{cNeeds} & \sqgray & \sqgray  & \textbf{T} & \sq{cMod} & \sqgray & \sqgray & \sq{cMod} & \sqgray \\
Davalos et al. \cite{LLMsDavalosZSSMCBG25} & AIED & 2025 & General & \sq{cUser} & \sq{cUser} & \sq{cNeeds} & \sqgray & \sqgray & \sq{cNeeds}  & \textbf{T} & \sq{cMod} & \sqgray & \sq{cMod} & \sqgray & \sqgray \\
Daryanto et al. \cite{ConversateDaryantoDWSKR25} & CSCW & 2025 & PS & \sq{cUser} & \sqgray & \sqgray & \sqgray & \sq{cNeeds} & \sqgray  & \textbf{A} & \sq{cMod} & \sqgray & \sqgray & \sq{cMod} & \sqgray \\
Christie et al. \cite{AnChristieRLCTA25} & AIED & 2025 & STEM & \sq{cUser} & \sqgray & \sq{cNeeds} & \sqgray & \sqgray & \sqgray  & \textbf{T} & \sq{cMod} & \sqgray & \sq{cMod} & \sqgray & \sqgray \\
Cheng et al. \cite{OakChengZXHYHZSPRC25} & UIST & 2025 & HSS & \sq{cUser} & \sqgray & \sqgray & \sq{cNeeds} & \sqgray & \sq{cNeeds}  & \textbf{T} & \sq{cMod} & \sq{cMod} & \sqgray & \sqgray & \sq{cMod} \\
Chen et al. \cite{StuGPTVizChenWXSLZQ25} & VIS & 2025 & STEM & \sqgray & \sq{cUser} & \sq{cNeeds} & \sqgray & \sqgray & \sq{cNeeds}  & \textbf{T} & \sq{cMod} & \sqgray & \sq{cMod} & \sqgray & \sqgray \\
Chen et al. \cite{CoGraderChenWLLSZQ25} & UIST & 2025 & General & \sqgray & \sq{cUser} & \sq{cNeeds} & \sq{cNeeds} & \sqgray & \sqgray  & \textbf{T} & \sq{cMod} & \sqgray & \sq{cMod} & \sqgray & \sqgray \\
Chen et al. \cite{CharacterizingChenT0YFMXWSH25} & CHI & 2025 & General & \sq{cUser} & \sq{cUser} & \sq{cNeeds} & \sqgray & \sq{cNeeds} & \sq{cNeeds}  & \textbf{T} & \sq{cMod} & \sq{cMod} & \sq{cMod} & \sq{cMod} & \sqgray \\
Chen et al. \cite{AChenPBCS25} & CHI & 2025 & PS & \sq{cUser} & \sq{cUser} & \sq{cNeeds} & \sqgray & \sq{cNeeds} & \sq{cNeeds}  & \textbf{I} & \sq{cMod} & \sq{cMod} & \sqgray & \sqgray & \sqgray \\
Chaudhury et al. \cite{MILESTONESChaudhuryHKDDC25} & CHI & 2025 & General & \sq{cUser} & \sqgray & \sq{cNeeds} & \sq{cNeeds} & \sqgray & \sqgray  & \textbf{T} & \sq{cMod} & \sqgray & \sq{cMod} & \sqgray & \sqgray \\
Cai et al. \cite{AiGetCaiJKC0HH25} & CHI & 2025 & General & \sq{cUser} & \sqgray & \sqgray & \sqgray & \sq{cNeeds} & \sq{cNeeds}  & \textbf{V} & \sq{cMod} & \sq{cMod} & \sqgray & \sq{cMod} & \sqgray \\
Buchem et al. \cite{JobBuchemBG25} & AIED & 2025 & Others & \sq{cUser} & \sqgray & \sq{cNeeds} & \sqgray & \sq{cNeeds} & \sqgray  & \textbf{A} & \sqgray & \sqgray & \sqgray & \sq{cMod} & \sqgray \\
Bodonhelyi et al. \cite{FromBodonhelyiTOBK25} & CHI & 2025 & STEM & \sq{cUser} & \sqgray & \sq{cNeeds} & \sq{cNeeds} & \sqgray & \sqgray  & \textbf{V} & \sq{cMod} & \sqgray & \sqgray & \sqgray & \sqgray \\
Attygalle et al. \cite{TextToImageAttygalleKQCG25} & IUI & 2025 & LC & \sq{cUser} & \sqgray & \sq{cNeeds} & \sqgray & \sqgray & \sqgray  & \textbf{T} & \sq{cMod} & \sq{cMod} & \sqgray & \sqgray & \sqgray \\
Arakawa et al. \cite{UbiLearnArakawaNY25} & CSCW & 2025 & LC & \sq{cUser} & \sqgray & \sq{cNeeds} & \sq{cNeeds} & \sqgray & \sq{cNeeds}  & \textbf{A} & \sq{cMod} & \sqgray & \sqgray & \sq{cMod} & \sqgray \\
Zhang et al. \cite{MathemythsZhangLZJYX24} & CHI & 2024 & STEM & \sq{cUser} & \sqgray & \sq{cNeeds} & \sqgray & \sq{cNeeds} & \sq{cNeeds}  & \textbf{A} & \sqgray & \sqgray & \sqgray & \sq{cMod} & \sqgray \\
Yan et al. \cite{VizChatYanZEJALGM24} & AIED & 2024 & General & \sq{cUser} & \sq{cUser} & \sq{cNeeds} & \sqgray & \sqgray & \sqgray  & \textbf{T} & \sq{cMod} & \sqgray & \sq{cMod} & \sqgray & \sqgray \\
\bottomrule
\end{tabular*}
\end{table*}

\begin{table*}[h!]
\caption{Analysis of GenAI Educational Papers (3 of 3)}
\label{tab:paper_analysis_appendix_end}
\Description{Part 3 of a three-part table listing 111 studies. Each row records a reference, publication venue and year, domain, target users, needs, primary input, and output modalities. Filled squares indicate the categories that apply to a study.}
\centering
\normalsize
\setlength{\tabcolsep}{4pt}
\renewcommand{\arraystretch}{1.13}
\begin{tabular*}{\textwidth}{@{\extracolsep{\fill}}l
  ccc !{\hspace{3pt}} cc !{\hspace{3pt}} cccc
  !{\hspace{3pt}} c !{\hspace{3pt}} ccccc@{}}
\toprule
& & & & \multicolumn{2}{c}{\textbf{Users}} & \multicolumn{4}{c}{\textbf{Needs}} & \textbf{Input} & \multicolumn{5}{c}{\textbf{Output Modality}} \\
\cmidrule(lr){5-6} \cmidrule(lr){7-10} \cmidrule(lr){12-16}
\textbf{Reference} & \textbf{Venue} & \textbf{Year} & \textbf{Domain} & \textbf{L} & \textbf{E} & \textbf{R} & \textbf{A} & \textbf{E} & \textbf{B} & \textbf{Main} & \textbf{T} & \textbf{I} & \textbf{D} & \textbf{A} & \textbf{V} \\
\midrule
Vargas et al. \cite{CoVargasYSM24} & CHI & 2024 & PS & \sqgray & \sq{cUser} & \sq{cNeeds} & \sqgray & \sq{cNeeds} & \sqgray  & \textbf{I} & \sq{cMod} & \sq{cMod} & \sqgray & \sq{cMod} & \sqgray \\
Tang et al. \cite{EmoEdenTangCCCCDYS24} & CHI & 2024 & Others & \sq{cUser} & \sqgray & \sqgray & \sqgray & \sq{cNeeds} & \sqgray  & \textbf{A} & \sq{cMod} & \sq{cMod} & \sqgray & \sq{cMod} & \sqgray \\
Taneja et al. \cite{JillTanejaMKGRG24} & AIED & 2024 & General & \sq{cUser} & \sqgray & \sq{cNeeds} & \sqgray & \sqgray & \sqgray  & \textbf{T} & \sq{cMod} & \sqgray & \sqgray & \sqgray & \sqgray \\
Sivertsen et al. \cite{ExploringSivertsenL24} & DIS & 2024 & HSS & \sq{cUser} & \sqgray & \sq{cNeeds} & \sqgray & \sqgray & \sq{cNeeds}  & \textbf{I} & \sqgray & \sq{cMod} & \sqgray & \sq{cMod} & \sqgray \\
Shahriar et al. \cite{IShahriarM24} & AIED & 2024 & General & \sq{cUser} & \sqgray & \sq{cNeeds} & \sqgray & \sqgray & \sq{cNeeds}  & \textbf{T} & \sq{cMod} & \sqgray & \sqgray & \sqgray & \sqgray \\
Schmucker et al. \cite{RuffleSchmuckerXAM24} & AIED & 2024 & STEM & \sq{cUser} & \sqgray & \sq{cNeeds} & \sq{cNeeds} & \sq{cNeeds} & \sqgray  & \textbf{T} & \sq{cMod} & \sqgray & \sqgray & \sqgray & \sqgray \\
Neshaei et al. \cite{EnhancingNeshaeiRSW24} & IUI & 2024 & General & \sq{cUser} & \sqgray & \sq{cNeeds} & \sq{cNeeds} & \sqgray & \sqgray  & \textbf{T} & \sq{cMod} & \sqgray & \sqgray & \sqgray & \sqgray \\
Naik et al. \cite{GeneratingNaikYKMWMBSR24} & AIED & 2024 & STEM & \sq{cUser} & \sqgray & \sq{cNeeds} & \sqgray & \sqgray & \sqgray  & \textbf{T} & \sq{cMod} & \sqgray & \sqgray & \sqgray & \sqgray \\
Ma et al. \cite{HowMaSKW24} & AIED & 2024 & STEM & \sq{cUser} & \sqgray & \sq{cNeeds} & \sq{cNeeds} & \sqgray & \sqgray  & \textbf{T} & \sq{cMod} & \sqgray & \sqgray & \sqgray & \sqgray \\
Lyu et al. \cite{EMoolyLyuLATZKZ24} & UbiComp & 2024 & Others & \sq{cUser} & \sq{cUser} & \sqgray & \sqgray & \sq{cNeeds} & \sq{cNeeds}  & \textbf{I} & \sq{cMod} & \sq{cMod} & \sqgray & \sq{cMod} & \sqgray \\
Liu et al. \cite{HiTALiuHSW24} & AIED & 2024 & General & \sq{cUser} & \sq{cUser} & \sq{cNeeds} & \sqgray & \sqgray & \sqgray  & \textbf{T} & \sq{cMod} & \sq{cMod} & \sq{cMod} & \sqgray & \sqgray \\
Liu et al. \cite{ClassMetaLiuZZJHPR24} & CHI & 2024 & General & \sq{cUser} & \sq{cUser} & \sq{cNeeds} & \sqgray & \sq{cNeeds} & \sq{cNeeds}  & \textbf{A} & \sqgray & \sq{cMod} & \sqgray & \sq{cMod} & \sq{cMod} \\
Lim et al. \cite{HowLimLL24} & AIED & 2024 & Others & \sq{cUser} & \sq{cUser} & \sqgray & \sqgray & \sq{cNeeds} & \sq{cNeeds}  & \textbf{I} & \sqgray & \sq{cMod} & \sqgray & \sqgray & \sqgray \\
Leong et al. \cite{PuttingLeongPDPMM24} & CHI & 2024 & LC & \sq{cUser} & \sqgray & \sq{cNeeds} & \sq{cNeeds} & \sqgray & \sq{cNeeds}  & \textbf{T} & \sq{cMod} & \sqgray & \sqgray & \sqgray & \sqgray \\
Kazemitabaar et al. \cite{CodeAidKazemitabaarYWH24} & CHI & 2024 & STEM & \sq{cUser} & \sq{cUser} & \sq{cNeeds} & \sqgray & \sqgray & \sqgray  & \textbf{T} & \sq{cMod} & \sqgray & \sqgray & \sqgray & \sqgray \\
Jin et al. \cite{TeachJinLSK24} & CHI & 2024 & STEM & \sq{cUser} & \sqgray & \sq{cNeeds} & \sq{cNeeds} & \sqgray & \sqgray  & \textbf{T} & \sq{cMod} & \sq{cMod} & \sqgray & \sqgray & \sq{cMod} \\
Hedderich et al. \cite{AHedderichBZSMY24} & CHI & 2024 & STEM & \sq{cUser} & \sq{cUser} & \sq{cNeeds} & \sqgray & \sq{cNeeds} & \sq{cNeeds}  & \textbf{T} & \sq{cMod} & \sq{cMod} & \sqgray & \sqgray & \sqgray \\
He et al. \cite{DesigningHeMC24} & AIED & 2024 & LC & \sq{cUser} & \sqgray & \sq{cNeeds} & \sqgray & \sq{cNeeds} & \sqgray  & \textbf{A} & \sq{cMod} & \sqgray & \sqgray & \sq{cMod} & \sqgray \\
Göldi et al. \cite{IntelligentGoldiWNR24} & CHI & 2024 & LC & \sq{cUser} & \sqgray & \sq{cNeeds} & \sqgray & \sqgray & \sq{cNeeds}  & \textbf{T} & \sq{cMod} & \sqgray & \sqgray & \sqgray & \sqgray \\
Fan et al. \cite{StoryPromptFanCHYM0L24} & CHI EA & 2024 & Others & \sq{cUser} & \sq{cUser} & \sq{cNeeds} & \sq{cNeeds} & \sq{cNeeds} & \sqgray  & \textbf{A} & \sq{cMod} & \sq{cMod} & \sqgray & \sqgray & \sqgray \\
Fan et al. \cite{LessonPlannerFanCWP24} & UIST & 2024 & STEM & \sqgray & \sq{cUser} & \sq{cNeeds} & \sq{cNeeds} & \sqgray & \sqgray  & \textbf{T} & \sq{cMod} & \sqgray & \sqgray & \sqgray & \sqgray \\
Choi et al. \cite{VIVIDChoiLLK24} & CHI & 2024 & General & \sqgray & \sq{cUser} & \sq{cNeeds} & \sq{cNeeds} & \sqgray & \sqgray  & \textbf{V} & \sq{cMod} & \sqgray & \sqgray & \sqgray & \sqgray \\
Cheng et al. \cite{TreeQuestionChengXJ24} & CSCW & 2024 & STEM & \sqgray & \sq{cUser} & \sqgray & \sq{cNeeds} & \sqgray & \sqgray  & \textbf{T} & \sq{cMod} & \sqgray & \sq{cMod} & \sqgray & \sqgray \\
Cheng et al. \cite{ScientificChengGRRSXLVLWC24} & CHI & 2024 & STEM & \sq{cUser} & \sqgray & \sq{cNeeds} & \sq{cNeeds} & \sq{cNeeds} & \sq{cNeeds}  & \textbf{T} & \sq{cMod} & \sq{cMod} & \sqgray & \sqgray & \sqgray \\
Chen et al. \cite{TowardsChenCSKSMAWH24} & CHI & 2024 & General & \sq{cUser} & \sqgray & \sqgray & \sq{cNeeds} & \sqgray & \sqgray  & \textbf{V} & \sqgray & \sqgray & \sqgray & \sqgray & \sq{cMod} \\
Chen et al. \cite{RetAssistChenLH0MZP24} & DIS & 2024 & LC & \sq{cUser} & \sqgray & \sq{cNeeds} & \sqgray & \sq{cNeeds} & \sqgray  & \textbf{A} & \sq{cMod} & \sq{cMod} & \sqgray & \sq{cMod} & \sqgray \\
Chen et al. \cite{ChatScratchChenXCSWS24} & CHI & 2024 & STEM & \sq{cUser} & \sqgray & \sq{cNeeds} & \sq{cNeeds} & \sq{cNeeds} & \sqgray  & \textbf{A} & \sq{cMod} & \sq{cMod} & \sqgray & \sq{cMod} & \sqgray \\
Chen et al. \cite{BIDTrainerChenJXCSCZ24} & CHI & 2024 & STEM & \sq{cUser} & \sqgray & \sq{cNeeds} & \sqgray & \sq{cNeeds} & \sqgray  & \textbf{T} & \sq{cMod} & \sqgray & \sqgray & \sqgray & \sqgray \\
Ng et al. \cite{RealNgKFO23} & AIED & 2023 & STEM & \sq{cUser} & \sqgray & \sq{cNeeds} & \sqgray & \sq{cNeeds} & \sq{cNeeds}  & \textbf{A} & \sq{cMod} & \sqgray & \sqgray & \sq{cMod} & \sq{cMod} \\
Lu et al. \cite{ReadingQuizMakerLuFH0W23} & CHI & 2023 & General & \sqgray & \sq{cUser} & \sq{cNeeds} & \sq{cNeeds} & \sqgray & \sqgray  & \textbf{T} & \sq{cMod} & \sq{cMod} & \sq{cMod} & \sqgray & \sqgray \\
Lee et al. \cite{DAPIELee0KYK23} & CHI & 2023 & STEM & \sq{cUser} & \sqgray & \sq{cNeeds} & \sq{cNeeds} & \sq{cNeeds} & \sqgray  & \textbf{T} & \sq{cMod} & \sqgray & \sq{cNeeds} & \sqgray & \sqgray \\
Clarke et al. \cite{FakeForwardClarkeXZDMBL23} & CHI & 2023 & General & \sq{cUser} & \sqgray & \sq{cNeeds} & \sqgray & \sq{cNeeds} & \sq{cNeeds}  & \textbf{V} & \sqgray & \sqgray & \sqgray & \sqgray & \sq{cMod} \\
Chopade et al. \cite{TaskChopadePLK23} & AIED & 2023 & LC & \sq{cUser} & \sqgray & \sq{cNeeds} & \sqgray & \sqgray & \sq{cNeeds}  & \textbf{V} & \sq{cMod} & \sqgray & \sq{cMod} & \sqgray & \sqgray \\
Wambsganss et al. \cite{DesigningWambsganssZSKKL22} & CSCW & 2022 & General & \sq{cUser} & \sqgray & \sq{cNeeds} & \sqgray & \sq{cNeeds} & \sqgray  & \textbf{A} & \sq{cMod} & \sqgray & \sqgray & \sqgray & \sqgray \\
Wambsganss et al. \cite{AdaptiveWambsganss0KL22} & CHI & 2022 & General & \sq{cUser} & \sqgray & \sq{cNeeds} & \sqgray & \sq{cNeeds} & \sqgray  & \textbf{T} & \sq{cMod} & \sqgray & \sq{cMod} & \sqgray & \sqgray \\
Arakawa et al. \cite{VocabEncounterArakawaYK22} & CHI & 2022 & LC & \sq{cUser} & \sqgray & \sq{cNeeds} & \sqgray & \sqgray & \sq{cNeeds}  & \textbf{T} & \sq{cMod} & \sqgray & \sqgray & \sqgray & \sqgray \\
\bottomrule
\end{tabular*}
\end{table*}

\subsection{Interaction Mechanism Codebook}

Table~\ref{tab:layer2_codebook} reports the frozen codebook for the 21 multi-label Layer-2 interaction mechanisms inductively derived from a 40-paper seed set, specifying each tag's definition, decision rule, and anchor example.

\begin{table*}[h!]
\caption{Codebook of the 21 Layer-2 interaction mechanisms grouped
by need family (\textit{Regulation}: R1a--R4a; \textit{Agentic}: A1a--A2b;
\textit{Emotional}: E1a--E2b; \textit{Behavioral}: B1a--B2c).
Asterisks ($^*$) mark the three tags with $\kappa < 0.70$ whose boundary
rules were sharpened.}
\label{tab:layer2_codebook}
\Description{The first 11 rows of the Layer-2 interaction mechanism codebook,
covering the Regulation and Agentic need families. Each row lists a tag,
mechanism name, observable UI definition, decision rule, and anchor example.}

\centering
\small
\setlength{\tabcolsep}{3.5pt}
\renewcommand{\arraystretch}{1.10}

\begin{tabularx}{\textwidth}{@{}l
  >{\hsize=.72\hsize\linewidth=\hsize\raggedright\arraybackslash}X
  >{\hsize=1.12\hsize\linewidth=\hsize\raggedright\arraybackslash}X
  >{\hsize=1.56\hsize\linewidth=\hsize\raggedright\arraybackslash}X
  >{\hsize=.60\hsize\linewidth=\hsize\raggedright\arraybackslash}X
  @{}}
\toprule
\textbf{Tag} & \textbf{Mechanism} & \textbf{Definition} &
\textbf{Decision Rule} & \textbf{Anchor Example} \\
\midrule
\multicolumn{5}{@{}l}{\textit{Regulation}} \\

R1a & Planning-First Workflow
  & Gates AI solutions behind learner planning steps or multi-level hint progression.
  & Include if UI enforces pre-generation planning or progressive hint unlocking;
    exclude un-gated Socratic chat prompts.
  & \textit{AIMS}\newline\cite{PlanPhungCWSB25} \\

R1b & Deliberate Friction
  & Uses physical controls or paced workflows to slow prompt-to-output consumption.
  & Include only for tangible blocks, dials, or deliberate UI pacing barriers;
    exclude ordinary latency or standard VR controllers.
  & \textit{Prompt Machine}\newline\cite{PromptLindrupJWBRN25} \\

R1c & Metacognitive Self-Reflection
  & Externalizes evolving mastery states or structured metacognitive reflection prompts.
  & Include if UI renders an inspectable competency model or history-linked
    reflection view; exclude static quiz scores.
  & \textit{OLiMent}\newline\cite{OLiMentYuanFLK25} \\

R2a & Learner--LLM Co-Decomposition
  & Decomposes complex tasks into editable subgoal trees, blocks, or argument maps.
  & Include if task logic is manipulated as an interactive graph or tree
    alongside generation; exclude static bullet lists.
  & \textit{DBox}\newline\cite{DBoxMaWZMW25} \\

R2b & Structuring Videos and Interaction Logs
  & Converts linear lecture videos into hierarchical notes or chat logs into visual analytics.
  & Include if UI segments videos into navigable hierarchies or visualizes
    interaction traces on dashboards (including LLM chart overlays).
  & \textit{StuGPTViz}\newline\cite{StuGPTVizChenWXSLZQ25} \\

R3a & Multimodal Dual Coding
  & Synchronizes generated imagery, plots, or sketches with verbal explanations.
  & Include if visual outputs are paired with target concepts to aid comprehension
    or recall; exclude purely decorative avatars.
  & \textit{RetAssist}\newline\cite{RetAssistChenLH0MZP24} \\

R4a & Informational Constraints \& Constrained Direct Manipulation
  & Bounds generation to verified corpora with citations or structured widget inputs.
  & Include if UI exposes source-grounded traceability (RAG) or constrains
    prompting via parameterized menus, tables, or storyboards.
  & \textit{GLITTER}\newline\cite{GLITTERPengYZL25} \\

\midrule
\multicolumn{5}{@{}l}{\textit{Agentic}} \\

A1a & Teachable Agents
  & Casts AI as a novice tutee or simulated student whose errors users diagnose.
  & Include if the user instructs, critiques, or practices teaching on a fallible
    AI tutee; exclude standard quiz-asking AI tutors.
  & \textit{HypoCompass}\newline\cite{HowMaSKW24} \\

A1b$^*$ & Structural Authorship
  & Separates human-authored macro-blueprints or rubrics from AI-instantiated details.
  & Include only when UI separates user-owned macro-structure (rubrics, logic blocks,
    review canvas) from AI micro-suggestions with explicit accept/edit actions;
    exclude plain prompt editing.
  & \textit{ChatScratch}\newline\cite{ChatScratchChenXCSWS24} \\

A2a & Co-Creation through Iterative Decision-Making
  & Provides shared canvases or branching panels where users steer each generative turn.
  & Include if users iteratively direct open-ended artifacts via branching
    options or localized canvas edits across turns.
  & \textit{StoryPrompt}\newline\cite{StoryPromptFanCHYM0L24} \\

A2b & Grounding AI in Personalized Experience
  & Grounds generation in learner-supplied life logs, sketches, or cultural artifacts.
  & Include if generation requires authentic user-authored seeds (drawings,
    recorded conversations, personal contexts) rather than preset topics.
  & \textit{UbiLearn}\newline\cite{UbiLearnArakawaNY25} \\

\bottomrule
\end{tabularx}%

\end{table*}

\begin{table*}[h!]
\ContinuedFloat
\captionsetup{list=no}
\caption{Codebook of the 21 Layer-2 interaction mechanisms
(continued). Asterisks ($^*$) mark tags with $\kappa < 0.70$ whose
boundary rules were sharpened.}
\Description{The remaining 10 rows of the Layer-2 interaction mechanism
codebook, covering the Emotional and Behavioral need families. Each row
lists a tag, mechanism name, observable UI definition, decision rule,
and anchor example.}

\centering
\small
\setlength{\tabcolsep}{3.5pt}
\renewcommand{\arraystretch}{1.10}

\begin{tabularx}{\textwidth}{@{}l
  >{\hsize=.72\hsize\linewidth=\hsize\raggedright\arraybackslash}X
  >{\hsize=1.12\hsize\linewidth=\hsize\raggedright\arraybackslash}X
  >{\hsize=1.56\hsize\linewidth=\hsize\raggedright\arraybackslash}X
  >{\hsize=.60\hsize\linewidth=\hsize\raggedright\arraybackslash}X
  @{}}
\toprule
\textbf{Tag} & \textbf{Mechanism} & \textbf{Definition} &
\textbf{Decision Rule} & \textbf{Anchor Example} \\
\midrule
\multicolumn{5}{@{}l}{\textit{Emotional}} \\

E1a & Non-Judgmental Buffer
  & Frames empathetic AI personas or private rehearsal spaces to lower evaluation anxiety.
  & Include if an AI persona or rehearsal loop explicitly targets performance
    anxiety, fear of judgment, or speaking apprehension.
  & \textit{KELLY}\newline\cite{SupportingHeGYCSM25} \\

E1b & Ideal Self
  & Synthesizes self-similar avatars or videos depicting competent future performance.
  & Include if UI generates visual/audio representations of the learner's
    future or identity-aligned self to build self-efficacy.
  & \textit{FakeForward}\newline\cite{FakeForwardClarkeXZDMBL23} \\

E1c$^*$ & Virtual Peers and Simulated Social Presence
  & Populates solitary learning with AI co-learners, virtual classmates, or peer danmaku.
  & Include only when AI agents act as lateral peers alongside the learner
    (synced danmaku, multi-peer room) for ambient co-presence;
    exclude teachable tutees (A1a) and 1-on-1 tutors (E1a).
  & \textit{ClassComet}\newline\cite{ClassCometJiAZ25} \\

E2a & Facilitating Family Learning
  & Surfaces live discussion starters and teachable moments during shared family media/play.
  & Include if UI mediates dyadic adult--child co-viewing, co-reading,
    or co-play with contextual conversation scaffolds.
  & \textit{eaSEL}\newline\cite{eaSELShenCFS25} \\

E2b & Promoting Peer Collaboration
  & Monitors multi-human group dynamics and intervenes to balance participation and tone.
  & Include if AI tracks multi-party human collaboration and surfaces
    turn-taking, impasse, or socio-emotional interventions.
  & \textit{Jigsaw Agent}\newline\cite{PiecingDohertyPBZDBPH25} \\

\midrule
\multicolumn{5}{@{}l}{\textit{Behavioral}} \\

B1a & Transforming Daily Moments
  & Triggers micro-learning prompts from everyday surroundings via AR, watch, or browser overlays.
  & Include if learning prompts are contextually triggered during daily
    non-classroom routines via wearable, mobile AR, or ambient overlays.
  & \textit{AiGet}\newline\cite{AiGetCaiJKC0HH25} \\

B1b & Simulating Physicality and Craft
  & Couples physical movement, craft, or clinical/musical actions with real-time AI feedback.
  & Include if bodily or sensorimotor actions are tracked or guided in VR or
    mixed reality, robotics, or physical craft; exclude desktop mouse/keyboard tasks.
  & \textit{SandTouch}\newline\cite{SandTouchLiuRFLHW0025} \\

B2a$^*$ & Visualizing Effort for Habit Formation
  & Visualizes session consistency, time-on-task, or behavioral milestones across time.
  & Include only when UI renders temporal effort logs (timelines, pulses, milestones)
    to reinforce study habits; exclude conceptual mastery views without temporal
    effort tracking (R1c).
  & \textit{MILESTONES}\newline\cite{MILESTONESChaudhuryHKDDC25} \\

B2b & Generative Gamification and Continuous Engagement
  & Sustains practice via unscripted GenAI game worlds, quests, or adversarial role-play.
  & Include if practice uses game states (quests, win/loss, red-teaming)
    driven by dynamic GenAI progression rather than fixed scripts.
  & \textit{Cracking Aegis}\newline\cite{CrackingFuLYNL25} \\

B2c & Mobilizing the Learning Ecosystem
  & Equips parents, therapists, or teachers with low-barrier routines to sustain learner practice.
  & Include if UI scaffolds non-expert caregivers or instructors to co-participate
    in or orchestrate recurring behavioral routines.
  & \textit{BrickSmart}\newline\cite{BrickSmartLiuZZWZXNZX25} \\

\bottomrule
\end{tabularx}%

\end{table*}

\clearpage

\end{document}